\documentclass[10pt,letterpaper]{article}
\usepackage[letterpaper,margin=1in]{geometry}
\usepackage{graphicx} 
\usepackage{amsmath,amssymb,amsthm}
\usepackage{amsmath}
\usepackage{tikz}
\usetikzlibrary{arrows.meta,positioning}
\usepackage{booktabs} 
\usepackage{makecell}
\usepackage{algorithm}
\usepackage{algorithmic}

\usepackage[
  backend=biber,
  style=alphabetic,
  maxalphanames=3,
  minalphanames=3
]{biblatex}
\usepackage[colorlinks=true, citecolor=blue, linkcolor=blue, urlcolor=blue]{hyperref}
\usepackage[capitalise,nameinlink]{cleveref}

\newcommand{\Unif}{\operatorname{Unif}}

\newcommand{\E}{\mathbb{E}}

\DeclareMathOperator{\supp}{supp}

\newtheorem{lemma}{Lemma}
\newtheorem{theorem}{Theorem}
\newtheorem{corollary}{Corollary}
\newtheorem{definition}{Definition}

\newtheorem{remark}{Remark}

\usepackage{enumitem}

\newcommand{\bit}{\{0,1\}}

\newcommand{\TV}{\operatorname{TV}}

\newcommand{\Ppoly}{\mathsf{P/poly}}
\newcommand{\HeurPpoly}{\mathsf{HeurP/poly}}
\newcommand{\HeurBPPsamp}{\mathsf{HeurBPP/samp}}
\newcommand{\BPPsamp}{\mathsf{BPP/samp}}

\newcommand{\BPP}{\mathsf{BPP}}
\newcommand{\NP}{\mathsf{NP}}
\newcommand{\HeurBPPsNPpoly}{\mathsf{HeurBPP}^\mathsf{NP}/\mathsf{poly}}

\newcommand{\FBQP}{\mathsf{FBQP}}

\newcommand{\SampBPP}{\mathsf{SampBPP}}
\newcommand{\SampBQP}{\mathsf{SampBQP}}

\newcommand{\BQP}{\mathsf{BQP}}

\newcommand{\HeurBPPsNP}{\mathsf{HeurBPP}^\mathsf{NP}}
\newcommand{\HeurPsNPpoly}{\mathsf{HeurP}^\mathsf{NP}/\mathsf{poly}}

\newcommand{\PromiseBQP}{\mathsf{PromiseBQP}}

\newcommand{\TFNP}{\mathsf{TFNP}}
\newcommand{\FNP}{\mathsf{FNP}}
\newcommand{\coNP}{\mathsf{coNP}}

\newcommand{\MMD}{\mathrm{MMD}}
\newcommand{\poly}{\mathrm{poly}}

\usepackage{physics}

\title{Towards understanding quantum advantage in generative modeling }

\author{
  Andrii Kurkin\thanks{\texttt{a.kurkin@liacs.leidenuniv.nl}}
  \qquad
  Riccardo Molteni \thanks{\texttt{r.molteni@liacs.leidenuniv.nl}}
  \qquad
  Vedran Dunjko\thanks{\texttt{v.dunjko@liacs.leidenuniv.nl}}
  \\[0.7em]
  {\small applied Quantum algorithms (aQa),
 Leiden University, The Netherlands}
}
\date{}

\begin{document}

\maketitle

\begin{abstract}
Quantum computers allow sampling from distributions that are believed to be hard to sample from classically, which makes generative modeling a natural place to look for quantum advantage in learning.
However, the computational task of sampling differs conceptually from learning, and so computational advantages may not imply learning advantages.
In this paper, working in a generative PAC framework, we analyze the criteria under which quantum models can offer provable learning separations.
We classify separations by the source of hardness: either \emph{generation} of new samples from the learned model, or \emph{identification} of the specification of the correct model that produces the data.
For the former, we give a sufficient condition and construct distributional concept classes that satisfy it. This allows us to rigorously prove learning separations in new settings.
For the identification case, in the proper learning setting, we exhibit genuinely quantum distributional concept classes that demonstrate such a separation, going beyond previously known cryptography-based constructions.
We then turn to the promising \emph{train-on-classical, deploy-on-quantum} paradigm, in which models are trained classically, but sampling from them is believed to be classically hard in total variation, so a quantum computer is needed at deployment.
For these models, we raise two questions: whether they can exhibit learning separations, and whether their deployment can be spoofed classically under an efficiently checkable criterion, namely moment matching.
For the first, we provide an affirmative answer with respect to total variation, using our general stringent sufficient criteria. Under moment matching, in contrast, empirical resampling of the dataset already matches all moments without any learning.
In this second case, we also provide classical spoofing algorithms in some regimes, but argue that hardness cannot be ruled out in general.
\end{abstract}

\tableofcontents

\section{Introduction}
Generative modeling is a promising application of quantum computers in machine learning.
Quantum circuits naturally define probability distributions through the Born rule~\cite{benedetti2019generative,liu2018differentiable}, and for several families, including IQP circuits and boson-sampling interferometers, sampling from these distributions is believed to be classically intractable~\cite{aaronson2011computational,bremner2011classical,bremner2016average}.
Coyle et al.~\cite{coyle2020born} used this hardness to motivate quantum generative models, but left open whether they can offer an advantage in learning.
Indeed, this hardness concerns a \emph{computational} problem called sampling: given the description of a circuit, produce samples from a distribution close to its output distribution.
In \emph{learning}, by contrast, no circuit is given: the learner receives only samples from a target distribution and must output a generator whose output distribution is close to it.
Given this distinction, then, it does not straightforwardly follow that computational hardness gives rise to a learning separation.
In supervised learning, formal learning separations have been characterized as stemming from two distinct sources. 
The first is the hardness of evaluating the target function~\cite{huang2021power,gyurik2023exponential}, and the second stems from the hardness of identifying the correct target from data~\cite{molteni2025quantum}.
As we discuss shortly, for generative models, which (when trained) take no input, the hardness of sampling route does not allow to immediately conclude hardness. One of the first and few proven separations in a generative setting proven in~\cite{Sweke_2021} follows the second route: each of the possible target distributions has an efficient classical generator, but the right one is hard to identify from data. 
In the first line, the generative analog is the hardness of \emph{generation}, i.e. of a sampling problem whose only input is the size: since a classical learner must output a classical generator, a target that no efficient classical algorithm can generate cannot be learned classically. 
This idea underlies recent arguments for generative quantum  advantage~\cite{huang2025generative}. For it to work, however, the hardness must hold for \emph{approximate} sampling and against algorithms \textit{which crucially have access to samples from the target distribution}, since
this is available in the learning context. A sufficient condition for the latter is hardness against a strong variant of non-uniform algorithms. Existing results provide only part of this: they hold only for exact sampling~\cite{aaronson2011computational,huang2025generative}, only against
uniform algorithms~\cite{molteni2025quantum}, or only relative to an oracle~\cite{blanc2025power}, but not for the whole combination.
Another question is whether finding the right model can remain classically hard when the distributions themselves are hard to generate classically.

On the practical side, recent works have shown that certain quantum generative models can be trained at scale entirely on a classical computer, with a quantum computer needed only for deployment.
This train-on-classical, deploy-on-quantum (TCDQ) paradigm was proposed for IQP circuit Born machines (IQP-QCBMs)~\cite{recio2025train} and extended to boson-sampling Born machines (BSBMs)~\cite{gottlieb2026efficient,kurkin2026universality}.
These models are trained with a maximum mean discrepancy (MMD) loss that reduces to moments of the model distribution, which can be estimated efficiently on a classical computer~\cite{nest2009simulating,kurkin2026universality}.
Since sampling is left to the quantum computer, the trained models can inherit the classical hardness of sampling from IQP circuits and boson samplers in total variation~\cite{aaronson2011computational,bremner2016average}.
Moreover, sparse IQP-QCBM architectures have been shown to avoid barren plateaus in MMD training while remaining classically hard to sample~\cite{shen2026characterizing}.
Finally, universality results~\cite{kurkin2025universality,kurkin2026universality} show that, with suitable extensions such as hidden qubits or classical postprocessing, these models are expressive enough to represent any distribution of interest.
Together, these results make TCDQ a promising candidate for useful quantum generative modeling: the models can be trained and preliminarily benchmarked with efficiently estimable criteria, without access to a quantum computer.
Despite these features, two important questions about the TCDQ models remain open.
First, it is open whether such models can exhibit learning separations at all: sampling hardness of deployment does not by itself make learning classically hard.
Further, the trainability of these models and the computational hardness of sampling from them remain active areas of research, with recent work identifying both obstacles and avenues for
progress~\cite{herbst2025limits,shen2026characterizing}.
Second, sampling hardness is established in total variation, whereas classical training certifies only that a limited set of moments match. 
It remains unclear whether a quantum computer is still needed at deployment if the trained model is benchmarked by this efficiently checkable moment-matching criterion.

The main contribution of the paper are the following:

\begin{itemize}

    \item \textbf{Generative modeling: learning separations.}
    We formalize quantum learning separations in generative modeling within the generative PAC framework, distinguishing the computational task of sampling from the learning task (\cref{sec:problems}).
    We then classify generative learning separations according to two sources of hardness: identifying the target generator from data and generating new samples from it (\cref{sec:separations}).

    \item \textbf{Separations from hardness of generation.} 
    We first establish a sufficient condition for singleton concept classes based on the hardness of approximate generation against non-uniform classical algorithms (\cref{lem:singleton}).
    We then extend this result to richer concept classes in which identification is a nontrivial but classically tractable learning problem (\cref{cor:cccq}).
    Under respective complexity-theoretic assumptions, we construct three families of distributions satisfying our sufficient condition: (i) $\BQP$-labeled distributions (\cref{lem:nonunif}), (ii) distributions arising from IQP sampling (\cref{thm:iqp-joint}), and (iii) distributions arising from boson sampling (\cref{thm:joint-bs-gpe}).
    For IQP sampling, we additionally show that the hard-to-generate distribution can be realized using a single fixed IQP circuit (\cref{rem:iqp-single}).

    \item \textbf{Separations from identification.} We establish identification learning separations for genuinely quantum distributional concept classes, going beyond previously known constructions whose concepts are efficiently classically generable~\cite{Sweke_2021}.
    In the proper learning setting, we provide two constructions: one in which the concept label can be recovered quantumly from a single sample, and another in which the information required to identify the concept is distributed across the dataset. 
    The latter separation relies on a stronger complexity-theoretic assumption and additional consistency requirements on the identification algorithm (\cref{thm:ident-exists,thm:identification}).

    \item \textbf{Learning separations in TCDQ models.} We show that quantum generative models within the 
    train-on-classical, deploy-on-quantum (TCDQ) paradigm can exhibit 
    generative learning separations with respect to total variation 
    distance. To this end, we embed our hard-to-generate distributions 
    into IQP quantum circuit Born machines and introduce a variant of boson-sampling Born machines that preserves efficient 
    classical estimation of the MMD training objective 
    (\cref{subsec:tcdq-embedding,def:rbsbm}).
    We investigate the possibility of embedding $\BQP$-labeled 
    distributions into polynomial-size IQP quantum circuit Born machines (\cref{lem:embeddable}).

\item \textbf{Classical spoofing of IQP circuits given a dataset.}
When the size of the dataset can depend on the requested tolerance,
direct resampling matches all target parity moments to within
$\epsilon$ with high probability using a number of samples
polynomial in the output dimension and $1/\epsilon$
(\cref{lem:empirical-moment-matching}).
We then consider whether samples from the trained circuit
can help a classical spoofer match its moments more accurately than
empirical resampling. We show that if a classical algorithm can efficiently spoof every IQP circuit with arbitrary parity-phase gates to any requested
inverse-polynomial tolerance using a dataset whose size is
polynomial in the number of qubits but independent of the tolerance,
then the same guarantee can be achieved efficiently from the
circuit description alone (\cref{thm:iqp-dilution}).

 \item \textbf{Classical spoofing with only the circuit description.}
   We consider the task of using only
the description of a trained quantum generator to construct a
classical sampler that reproduces the parity moments of the
quantum output distribution.
For this task, we show that IQP and boson-sampling circuits satisfying an anticoncentration condition 
    can be efficiently spoofed with respect to any supplied polynomial-size list of parity moments at constant accuracy (\cref{lem:entropy-reconstruction,thm:collision-spoofing}).
    For IQP circuits, we additionally provide an efficient spoofing algorithm for any linearly independent list of parities at inverse-polynomial accuracy, without requiring an anticoncentration assumption (\cref{sec:circuit-spoofing}).
    We investigate the computational complexity of constructing samplers from prescribed parity moments.
    For particular types of IQP circuits, we show the task belongs to $\TFNP\cap\FBQP$ (\cref{sec:circuit-spoofing}).
    At the same time, we construct two examples of quantum generative models, based on
the discrete logarithm and white-box Simon problems, for which
individual parity moments are efficiently computable classically,
yet simultaneously matching all parity moments to constant
accuracy is classically intractable under respective
complexity-theoretic assumptions (\cref{sec:circuit-spoofing}).

\end{itemize}

This paper is organized as follows.
In Section~\ref{sec:framework}, we introduce the gen-PAC framework and classify learning separations.
Section~\ref{sec:generation} studies separations from generation, and Section~\ref{sec:identification} studies separations from identification.
In Section~\ref{sec:tcdq}, we turn to the TCDQ paradigm: we embed hard distributions into classically trainable models and study moment matching and classical spoofing at deployment.
We conclude with discussion and open questions in Section~\ref{sec:conclusion}.

\section{Formalizing quantum advantage in generative modeling}\label{sec:framework}
In this section, we set up the framework used throughout the paper.
In~\cref{sec:problems}, we recall sampling problems and their complexity classes, and formalize generative modeling as a learning problem in the gen-PAC framework.
In Section~\ref{sec:separations}, we define learning separations, explain why sampling hardness does not directly yield them (unlike in supervised learning), and classify them by the source of hardness: identifying the right generator or generating new samples.

\textbf{Remark:} \textit{At the time of writing, there has been dramatic advances in resolving conjectures and open questions in mathematics and complexity theory using AI. At present, ETH is disproven, but BQP is still not believed to be even in the polynomial hierarchy, Factoring and discrete logarithm are still not expected to be in P/poly, let alone P, and stating something is NP-hard is used as strong evidence that something is intractable. We cannot be certain all these assumptions will not be resolved as proven or overturned in the nearest term.}

\subsection{Sampling and learning problems}\label{sec:problems}
Following~\cite{aaronson2011computational,aaronson2014equivalence}, a \emph{sampling problem} is a family of distributions $\{D_x\}_{x\in\{0,1\}^*}$, where $D_x$ is supported on $\{0,1\}^{\mathrm{poly}(|x|)}$.
Solving it means producing, given a circuit specification $x$, a sample from a distribution close to $D_x$.

\begin{definition}[$\SampBPP$, $\SampBQP$]
\label{def:sampbpp}
A sampling problem $\{D_x\}_x$ is in $\SampBPP$ (resp. $\SampBQP$) if there is a randomized classical (resp. quantum)
algorithm that, given $x$ and $0^{\lceil 1/\varepsilon\rceil}$, runs in time $\poly(|x|,1/\varepsilon)$ and outputs a sample from a distribution $D'_x$ with $\lVert D'_x-D_x\rVert_{\mathrm{TV}}\le\varepsilon$.
\end{definition}

Boson sampling and IQP sampling are sampling problems in $\SampBQP$ whose input $x$ describes an interferometer or a circuit. 
Their classical hardness is well established for exact sampling, assuming that the polynomial hierarchy does not
collapse~\cite{bremner2011classical,aaronson2011computational}. 
Hardness of approximate sampling, i.e. that these problems are not in $\SampBPP$, additionally relies on average-case conjectures about random inputs~\cite{aaronson2011computational,bremner2016average}.

The generative modeling setup corresponds to a distributional learning problem, defined by a concept class $\mathcal{D}=\{\mathcal{D}_n\}_n$ whose concepts are distributions: each $\mathcal{D}_n$ is a set of distributions over $\mathcal{X}_n$.
Solving it means producing, given polynomially many samples from an unknown target $D_n\in\mathcal{D}_n$, a generator whose output distribution is close to $D_n$ in total variation.
Unlike in a sampling problem, the learner is thus not given a description of the distribution, only samples from it. Following~\cite{kearns1994learnability,Sweke_2021}, we make this precise in a generative PAC-learning framework.

\begin{definition}[Gen-PAC learnability]\label{def:Efficient gen-PAC learnability}
Let $\mathcal{D} = \{\mathcal{D}_n\}_{n \in \mathbb{N}}$ be a distributional concept class, where each $\mathcal{D}_n$ is a set of distributions over  $\mathcal{X}_n$. We say that $\mathcal{D}$ is \emph{gen-PAC learnable} if there exists a generator hypothesis class $\mathcal{G} = \{\mathcal{G}_n\}_{n \in \mathbb{N}}$, where each $G_n \in \mathcal{G}_n$ is a generator whose output distribution $D_{G_n}$ is supported on $\mathcal{X}_n$, and a randomized learning algorithm $\mathcal{A}$ with the following property: for every $n \in \mathbb{N}$, every target distribution $D_n \in \mathcal{D}_n$, and every $\varepsilon, \delta \in (0,1)$, when given a dataset $T$ of size $\poly(n, 1/\varepsilon, 1/\delta)$ the learner outputs a specification of some generator $\mathcal A(T, \varepsilon, \delta, r) = G_n
\in \mathcal{G}_n$ satisfying
\begin{equation}\label{eq:PAC condition}
    \Pr_{r, T}\left[
    \|D_n - D_{G_n}\|_{\mathrm{TV}} \le \varepsilon
    \right] \geq 1 - \delta,
\end{equation}
The probability is taken over the draw of $T$ and the internal randomness of algorithm $r$.
If the learning algorithm runs in classical (or quantum) polynomial time $\mathcal{O}(\mathrm{poly}(n, 1/\varepsilon, 1/\delta))$, and the generator specification can be executed in time $\mathcal{O}(\mathrm{poly}(n,|G_n|))$, where $|G_n|$ is
the length of the specification, on a classical (or quantum) computer, we refer to the distributional concept class as \emph{efficiently} classically gen-learnable(or quantum gen-learnable, respectively).
\end{definition}

We will also need the stronger notion of proper learnability, in which the generators must produce distributions from the concept class itself.
\begin{definition}[Proper gen-PAC learnability]\label{def:proper-gen-PAC-learnability}
    A distributional concept class $\mathcal{D}=\{\mathcal{D}_n\}_{n\in\mathbb{N}}$ is \emph{properly gen-PAC learnable} if it is gen-PAC learnable with a generator hypothesis class $\mathcal{G}=\{\mathcal{G}_n\}_{n\in\mathbb{N}}$ such that $\mathcal{G}_n=\mathcal{D}_n$. The notions of classical and quantum efficiency are inherited from the definition of gen-PAC learnability.
\end{definition}

Sometimes it is convenient to work with concept classes with labeled concepts:
we write $\mathcal{D}_n=\{D_n^\alpha\}_{\alpha\in S_n}$,
where $S_n\subseteq\{0,1\}^{\poly(n)}$.
Each label $\alpha\in S_n$ specifies a distribution $D_n^\alpha$, and in the proper scenario it also specifies a generator $G_n^\alpha$ whose output distribution is $D_n^\alpha$.
In this labeled formulation, we require the learner to output a label $\tilde{\alpha}\in S_n$.
For every target label $\alpha\in S_n$, the success criterion is
\begin{equation}
    \Pr_{r,T}\left[
        \|D_n^\alpha-D_n^{\tilde{\alpha}}\|_{\mathrm{TV}}
        \leq\varepsilon
    \right]\geq 1-\delta,
\end{equation}
where $T$ consists of independent samples from $D_n^\alpha$ and $r$ denotes the learner's internal randomness.

\subsection{Learning separations}\label{sec:separations}
Section~\ref{sec:problems} introduced two kinds of problems: sampling problems, for which a quantum advantage means a separation between $\SampBPP$ and $\SampBQP$, and generative learning problems.
For the latter, we say that a distributional concept class $\mathcal{D}$ exhibits a \emph{learning separation} if it is efficiently quantumly but not efficiently classically gen-PAC learnable.
One might expect such separations to follow from sampling separations, in the same way as separations for supervised learning follow from separations between decision problems. 
We now explain why this is not the case. 

\paragraph{Comparison with supervised learning.} 
At first glance, the definition of efficient PAC learnability may appear to closely mirror its supervised learning counterpart considered in~\cite{gyurik2023exponential}. 
In the binary supervised PAC setting, each concept is a function $c_n:\bit^n\to\bit$, and the learning task is,
given a polynomial-size dataset $T=\{(x_i,c_n(x_i))\}_i$ with $x_i$ drawn from an input distribution $\mathcal{D}_n$, to output a hypothesis specification $h_n$ that is heuristically correct, meaning it agrees with $c_n(x)$ on most inputs under $\mathcal{D}_n$.
Thus, a concept class can be viewed as a distributional decision problem $(\mathcal{C}, \mathcal{D})$.
Assume a concept class $\mathcal{C}$ is efficiently PAC learnable under distribution $\mathcal{D}$.
Composing an efficient PAC learner with the hypothesis-evaluation step then yields a classical algorithm that, using the training set $T$, heuristically computes $c_n(x)$ on most inputs.
From a complexity-theoretic point of view, this places $(\mathcal{C}, \mathcal{D})$ in $\HeurBPPsamp$, the
set of problems which are decidable in polynomial time with sample advice. Crucially, an Adleman-type argument
derandomizes the sample-advice into a polynomial-size string, giving $\BPPsamp \subseteq \Ppoly$ \cite{huang2021power}, which was generalized for the heuristic case in~\cite{gyurik2023exponential}, giving a clean
sufficient condition for classical non-learnability: if $(\mathcal{C},\mathcal{D})\notin\HeurPpoly$, then the concept class is not classically efficiently PAC learnable under $\mathcal{D}$. 

A tempting analogy between sampling hardness and generative learning immediately comes.
Indeed, it is natural to hope that sampling complexity plays, for generative modeling, the role that decision complexity plays for supervised learning: \emph{sampling} separations ($\SampBPP$ vs.\ $\SampBQP$ or their heuristic variants) ``are about'' generative learning in the same way decision separations are about supervised
learning. Unfortunately, this analogy fails.
One obstruction is that the advice-derandomization argument used above does not extend to sampling complexity classes~\cite{aaronson2023qubit}.
Although this could have prevented one from obtaining an equally direct criterion by the same route, it is not the fundamental issue.
The deeper problem appears already at the level of how generative learning fits into the standard complexity-theoretic framework.
In the gen-PAC setting, each concept is a distribution $D_n$ over $\bit^n$, and the learning task is, given a polynomial-size dataset $T=\{x_i\}_i$ with $x_i\sim D_n$, to output a generator specification $G_n$ that produces samples from a distribution close to $D_n$ in total variation.
Composing an efficient gen-PAC learner with the generation step yields a classical algorithm that samples from such a distribution directly.
But here the parallel with the supervised case breaks completely.
In fact, the output is not a label computed per input $x$ but a \emph{sample} from a distribution, and there is no
input $x$ at all: the target distribution $D_n$ is a single fixed object. 
Decision classes describe maps from inputs to bits, while sampling classes describe maps from inputs to output distributions.
A gen-PAC learning problem of the form above has no corresponding input that is mapped to $D_n$.
There is therefore no immediate standard complexity class in which to place the algorithm obtained by composing learning and generation, and hence no direct analog of the sufficient condition for classical non-learnability available.

\paragraph{Categories of learning separations.}
Establishing sufficient conditions for learning separations in generative modeling requires subtle analysis that isolates each source of hardness in turn.
We classify learning separations according to whether learning (identifying the generator specification) and generation (producing new samples) are performed by classical (C) or quantum (Q) algorithms.
Table~\ref{tab: type separations} summarizes the four possible combinations of computational resources for these two tasks.
If the generator hypothesis class is quantumly evaluatable, then it does not matter whether we constrain the learning algorithm to be classical (CQ) or quantum (QQ).
More precisely, any distribution learning problem that is quantumly learnable using a quantumly evaluatable generator hypothesis class is also classically learnable using another quantumly evaluatable hypothesis class: CQ = QQ.
So, as far as the \emph{improper} setting is concerned, there are really only two distinct types of separation to consider: CC/QC and CC/QQ. We nonetheless retain the CC/CQ label in the classification above, since it becomes meaningful once the hypothesis class is constrained. In the \emph{proper} setting, the identity CQ = QQ no longer holds: the freedom to represent an arbitrary quantumly evaluatable hypothesis class is exactly what the collapse argument relies on (see details in~\cref{lem:cq-qq} of Appendix), and it is unavailable when the returned generator must lie in the concept class. We therefore state the following definition to cover both regimes.

\begin{table}[h]
\centering
\begin{tabular}{lcc}
\hline
 & \textbf{Classical generator} & \textbf{Quantum generator} \\
\hline
\textbf{Classical identifier} & CC & CQ \\
\hline
\textbf{Quantum identifier} & QC & QQ \\
\hline
\end{tabular}
\caption{Types of learning separations}\label{tab: type separations}
\end{table}

\begin{definition}[Generative learning separations classification]\label{def:gen-learning-separation}
A distributional concept class $\mathcal{D}$ exhibits:
\begin{enumerate}
    \item a \textbf{CC/QC separation} if $\mathcal{D} \in \mathrm{QC}$ but $\mathcal{D} \notin \mathrm{CC}$. Since the generators are classical, the hardness must lie in \emph{identification}: a quantum learner is needed to determine which classical generator approximates the target distribution, even though the generator itself can be executed classically.
    
    \item a \textbf{CC/CQ separation} if $\mathcal{D} \in \mathrm{CQ}$ but $\mathcal{D} \notin \mathrm{CC}$.
    In the improper setting, this coincides with a CC/QQ separation via $\mathrm{CQ} = \mathrm{QQ}$; 
    we single it out for the proper setting, where the collapse fails, and a classical learner equipped with a quantum generator is genuinely distinct from a fully quantum learner.
    
    \item a \textbf{CC/QQ separation} if $\mathcal{D} \in \mathrm{QQ}$ but $\mathcal{D} \notin \mathrm{CC}$. The hardness may lie in (a) \emph{identification} (this is actually CC/QQ separation), (b) \emph{generation} (the analog of evaluation), or (c) both: either a quantum computer is needed to find the right generator, or the generator itself requires quantum resources to sample from, or both.
\end{enumerate}
\end{definition}
Section~\ref{sec:generation} studies separations from generation (CC/CQ type), and Section~\ref{sec:identification} studies separations from identification (CC/QQ type).

\section{Generation separation}\label{sec:generation}

In this section, we study generation as a source of learning separations: the hardness lies not in identifying the right generator, but in running it to produce new samples.
In Section~\ref{sec:singleton}, we show that a single sequence of distributions that is hard to generate classically yields a separation for the corresponding singleton concept class, where nothing needs
to be identified, and we construct three such sequences, based on $\mathsf{BQP}$ decision problems, IQP sampling and boson sampling.
In Section~\ref{sec:beyond-singleton}, we extend this to richer concept classes, in which the right generator must first be identified from data, and show that a separation follows whenever this identification is classically efficient.

\subsection{Singleton separation and hard-to-generate families}
\label{sec:singleton}
Recall that a learned generator takes no input: for each size $n$, it produces samples from one fixed distribution.
In a sampling problem, by contrast, the input specifies which distribution to sample from.
This motivates the \emph{generation problem} of a sequence $\{D_n\}_n$ of distributions over
bitstrings, i.e. a sampling problem whose only input is the size: given $n$, produce samples from a distribution close to $D_n$. We define when this problem can be solved efficiently on a quantum and on a classical computer.

\begin{definition}[Efficient approximate generability]
\label{def:generable}
Let $\{D_n\}_n$ be a sequence of distributions over bitstrings.
\begin{enumerate}
\item $\{D_n\}_n$ is \emph{efficiently quantumly generable} if a quantum algorithm, given $n$ and $\varepsilon\in(0,1)$, runs in time $\mathrm{poly}(n,1/\varepsilon)$ and outputs a sample from a distribution $\varepsilon$-close to $D_n$ in total variation.
\item $\{D_n\}_n$ is \emph{efficiently classically generable to accuracy $\varepsilon$} if there is a family of classical circuits $\{C_n\}_n$ of size $\mathrm{poly}(n,1/\varepsilon)$ such that each $C_n$ acts on uniformly random bits and its output distribution $D_{C_n}$ satisfies $\lVert D_n-D_{C_n}\rVert_{\mathrm{TV}}\le\varepsilon$ for all sufficiently large $n$.
\end{enumerate}
\end{definition}

Both notions are approximate: they allow an error $\varepsilon$ in total variation, whereas exact generation requires the output distribution to equal $D_n$.
The simplest way to obtain a separation from generation is to remove the confounding issue of identification altogether, using singleton concept classes.

\begin{lemma}[Singleton separation]
\label{lem:singleton}
Let $\{D_n\}_n$ be efficiently quantumly generable, but not efficiently classically generable to accuracy $\varepsilon_0$, for some $\varepsilon_0\in\Omega(1/\mathrm{poly}(n))$.
Then the singleton concept class $\mathcal{D}=\{\{D_n\}\}_n$ exhibits a generative learning separation.
\end{lemma}

\begin{proof}
A quantum learner needs no data: its generator runs the quantum algorithm for $\{D_n\}_n$ at accuracy $\varepsilon$, in time $\mathrm{poly}(n,1/\varepsilon)$, so $\mathcal{D}$ is efficiently quantumly gen-PAC learnable.
Suppose, for contradiction, that an efficient classical learner $\mathcal{A}$ exists, and run it at accuracy $\varepsilon_0$ and any confidence $\delta\in(0,1)$.
Since its success probability is at least $1-\delta>0$, for every $n$ there are a dataset and randomness coins for which $\mathcal{A}$ outputs a classical generator $G_n^\star$ with $\lVert D_n-D_{G_n^\star}\rVert_{\mathrm{TV}}\le\varepsilon_0$.
Each $G_n^\star$ is a classical circuit of size $\mathrm{poly}(n,1/\varepsilon_0)$, so $\{G_n^\star\}_n$ generates $\{D_n\}_n$ to accuracy $\varepsilon_0$, contradicting the assumption.
\end{proof}

To apply~\cref{lem:singleton}, we need a family $\{D_n\}_n$ of distributions, one for each size $n$, that is efficiently quantumly generable, but not efficiently classically generable to some inverse-polynomial accuracy, even by a non-uniform algorithm. 
Constructing such families is challenging.
So far, approximate hardness of generation has been shown only relative to a random oracle~\cite{blanc2025power}, or only against uniform algorithms for the $\BQP$-labeled family~\cite{molteni2025quantum}, whose samples are pairs of a random instance of a $\BQP$ decision problem and its label.
We extend the latter result to non-uniform generators, which gives our simplest construction.

More interesting constructions would come from IQP and boson sampling.
The established hardness results, however, do not directly transfer to generation, since they concern sampling problems: given an input $x$ (a circuit or an interferometer), sample from its output distribution $D_x$.
Simply fixing one input $x_n$ for each size does not help: these results show that no efficient classical algorithm, given $x$, samples close to $D_x$ for all inputs $x$, but they do not rule out a family of polynomial-size classical circuits $\{C_n\}_n$ that generates $\{D_{x_n}\}_n$ to inverse-polynomial accuracy, with each $C_n$ built for the specific input $x_n$.
A natural bridge is to keep the input random and let the generator output it together with the
sample: we fix an input distribution $\mu_n$ and consider the joint distribution
\begin{equation}\label{eq:joint}
J_n(x,y):=\mu_n(x) D_x(y).
\end{equation}
If $\mu_n$ can be sampled efficiently and a quantum algorithm, given $x$ and $\varepsilon$, samples $\varepsilon$-close to $D_x$ in time $\mathrm{poly}(n,1/\varepsilon)$, then $\{J_n\}_n$ is efficiently quantumly generable, for instance by drawing $x\sim\mu_n$ classically and then sampling $y$ given $x$.
Moreover, for IQP sampling we will see that even a single fixed circuit suffices.

For sampling problems, the classical hardness of such joint distributions was previously shown only for exact generation, using postselection: conditioning an exact classical generator on its first output being a fixed $x^\ast$ yields exact samples from $D_{x^\ast}$.
A classical computer with postselection could then sample exactly from every $D_{x^\ast}$, which, for suitable families, collapses the polynomial hierarchy~\cite{bremner2011classical,aaronson2011computational, huang2025generative}.
The argument does not survive approximation: the event $x=x^\ast$ has exponentially small probability, so a generator that is $\varepsilon$-close to $J_n$ in total variation may be arbitrarily wrong on it.

We now give three families that, under some complexity-theoretic assumptions, are hard to generate classically, even approximately and by non-uniform algorithms.

\paragraph{1. Family of $\mathsf{BQP}$-labeled distributions.}
Consider $\mathcal L_P\in\mathsf{PromiseBQP}$ with characteristic functions $\{f_n\}_n$ and promise sets $\{P_n\}_n$. Let $U_{L_P,n}$ be the uniform distribution on $P_n$, which we assume can be sampled efficiently.
Define the $\BQP$-labeled distribution as follows: 
\begin{equation}\label{eq:BQP-labeled distribution}
J^{\mathrm{BQP}}_n(x,y):=U_{L_P,n}(x)\mathbf{1}[y=f_n(x)],
\end{equation}
i.e., uniformly random instances together with their labels, defined by the characteristic function of the language.
It is efficiently quantumly generable by running the $\PromiseBQP$ algorithm, amplified to the desired accuracy, on a uniformly random instance.

\begin{lemma}[$\BQP$-labeled: generation hardness]
\label{lem:nonunif}
If a family of $\BQP$-labeled distributions ${\{J_n^{\BQP}}\}_n$, specified by~\cref{eq:BQP-labeled distribution} is efficiently classically approximately generable as in~\cref{def:generable}, then
$(\mathcal L_P,U_{L_P})\in\mathsf{HeurP}^{\mathsf{NP}}/\mathsf{poly}$.
\end{lemma}
 
In words, if classical circuits could generate $\{J_n^{\BQP}\}_n$ to every inverse-polynomial accuracy, then a nonuniform polynomial-time classical algorithm with an $\NP$ oracle and polynomial advice could decide $L_P$ on most instances drawn from $U_{L_P}$. The assumption that no such algorithm exists is a non-uniform, average-case version of the standard conjecture that $\BQP$ is not contained in a low level of the polynomial hierarchy.
Under this assumption, the family of $\BQP$-labeled distributions is not efficiently approximately 
classically generable. 
The proof is a non-uniform version of the argument of~\cite{molteni2025quantum}: Lemma~15
turns a classical generator for $J^{\BQP}_n$ into an algorithm that
decides $\mathcal{L}_P$ on most instances, giving
$\HeurBPPsNPpoly$, and fixing its coins as advice
gives $\HeurPsNPpoly$.

\paragraph{2. Family from IQP sampling.}
We now consider IQP circuits~\cite{bremner2011classical,bremner2016average}, which are defined as $H^{\otimes n}UH^{\otimes n}$ applied to $|0^n\rangle$ and followed by a measurement in the computational basis, where $U$ is a diagonal unitary.
We build $U$ from $CZ$ and $CCZ$ gates, so it is specified by a string $b\in\{0,1\}^d$, with $d=\binom{n}{2}+\binom{n}{3}$, indicating which of the possible gates are present.
A $CZ$ gate on qubits $i,j$ multiplies $|x\rangle$ by $(-1)^{x_ix_j}$, and a $CCZ$ gate on qubits $i,j,k$ by $(-1)^{x_ix_jx_k}$.
Hence $U$ is the diagonal matrix $U_b=\sum_{x\in\{0,1\}^n}(-1)^{h_b(x)}|x\rangle\langle x|$, where $h_b$ is the cubic polynomial over $\bit^n$ given by the sum of the monomials of the gates present. The circuit outputs $s\in\{0,1\}^n$ with probability
\begin{equation}
D_b(s):=\big|\langle s|H^{\otimes n}U_bH^{\otimes n}|0^n\rangle\big|^2
=\mathrm{ngap}(h_b+s\cdot x)^2,
\end{equation}
where $\mathrm{ngap}(g):=2^{-n}\sum_{x\in\{0,1\}^n}(-1)^{g(x)}$ is the normalized difference between the numbers of zeros and ones of a polynomial $g$.
Output probabilities are thus squared normalized gaps of cubic polynomials, and approximating them up to the relative error is conjectured to be
$\#\mathsf{P}$-hard on average~\cite{bremner2016average}.
We define a joint distribution of the same structure of Eq.~\eqref{eq:joint} as follows:
\begin{equation}
J^{\mathrm{IQP}}_n(b,s):=2^{-d} \mu_n (b)D_b(s),
\end{equation}
where $\mu_n$ is the uniform distribution over $\{0,1\}^d$ i.e. circuit specifications, $D_b(s)$ distribution of IQP circuit, specified by $b$.

\begin{theorem}[IQP: generation hardness]
\label{thm:iqp-joint}
If $\{J^{\mathrm{IQP}}_n\}_n$ is efficiently classically approximately generable to accuracy $1/2000$, then a randomized algorithm with an $\mathsf{NP}^{\mathsf{NP}}$ oracle and polynomial advice approximates $\mathrm{ngap}(f)^2$ to relative error $1/4+o(1)$ for at least a $1/24$ fraction of uniformly random cubic polynomials $f$.
If, in addition, Conjecture~3 of~\cite{bremner2016average} holds, then the polynomial hierarchy collapses to its fourth level.
\end{theorem}

In words, a classical generator for $J_n^{\mathrm{IQP}}$ would allow us to approximate the output probabilities of random IQP circuits with an $\NP^{\NP}$ oracle.
Conjecture~3 of~\cite{bremner2016average} states that this approximation task is $\#\mathsf{P}$-hard, so the polynomial hierarchy would collapse.
The proof is given in Appendix~\ref{app:iqp}.
\begin{remark}[Family from a single IQP circuit]
\label{rem:iqp-single}
The input $b$ need not be drawn classically. For every $n$, there is an IQP
circuit on $n+2d$ qubits whose output distribution, after discarding $d$
uniformly random and independent output bits, is exactly $J^{\mathrm{IQP}}_n$.
The circuit is defined on a data register of $n$ qubits, a control register of $d$ qubits
and a record register of $d$ qubits, and its diagonal unitary is
\begin{equation}
U=\sum_{x\in\{0,1\}^n}\sum_{c,r\in\{0,1\}^d}(-1)^{h_c(x)+c\cdot r}\,
|x,c,r\rangle\langle x,c,r|.
\end{equation}
That is, the control qubit $c_k$ switches the $k$-th $CZ$ or $CCZ$ gate on or
off, which gives diagonal gates on at most four qubits, and a $CZ$ gate between
$c_k$ and the record qubit $r_k$ records this switch. Indeed, the amplitude of
an outcome $(s,t,u)$ on the three registers is
$2^{-(n+2d)}\sum_{x,c,r}(-1)^{h_c(x)+c\cdot r+s\cdot x+t\cdot c+u\cdot r}$, and
the sum over $r$ forces $c=u$, so this outcome has probability
$2^{-2d}\,\mathrm{ngap}(h_u+s\cdot x)^2=2^{-d}J^{\mathrm{IQP}}_n(u,s)$. Hence
$(u,s)\sim J^{\mathrm{IQP}}_n$, with the record register playing the role of
$b$, while $t$ is uniformly random and independent of $(u,s)$, and is
discarded.
\end{remark}

\paragraph{3. Family from boson sampling.}
In boson sampling~\cite{aaronson2011computational}, $n$ single photons enter the first $n$ of $m$ optical modes, pass through an interferometer, and the photon counts $S=(s_1,\dots,s_m)$ in all output modes are measured.
Only the first $n$ columns of the unitary describing the interferometer matter.
They form an $m\times n$ isometry $A$, and the counts $S$ occur with probability
\begin{equation}\label{eq:bs distribution}
p_A(S)=\frac{|\mathrm{Per}(A_S)|^2}{s_1!\cdots s_m!},
\end{equation}
where $A_S$ is the $n\times n$ matrix containing $s_i$ copies of the $i$-th row of $A$.
If $A$ is Haar-random and $m\gg n$, the $n\times n$ submatrices of $\sqrt{m} A$ are close to matrices $X$ with i.i.d.\ standard complex Gaussian entries.
Estimating their squared permanents is the problem $|\mathrm{GPE}|^2_\pm$~\cite{aaronson2011computational}: given such an $X$, output $|\mathrm{Per}(X)|^2$ to additive error $\varepsilon\,n!$, with probability at least $1-\delta$ over $X$ and the algorithm's coins, in time $\mathrm{poly}(n,1/\varepsilon,1/\delta)$.
This problem is conjectured to be $\#\mathsf{P}$-hard~\cite{aaronson2011computational}, and we write $|\mathrm{GPE}|^2_\pm\in\mathsf{Heur}(\mathsf{FBPP}^{\mathcal{O}})/\mathsf{poly}$ if it can be solved with an oracle $\mathcal{O}$ and polynomial advice.

To obtain a family, we draw $A$ from the Haar measure, round its entries to a finite label $a$, and program a nearby isometry $V(a)$.
Besides the number of photons $n$, the family has an accuracy parameter $t$: the hardness proof needs more modes and a finer rounding as the target accuracy improves, so we use $m=\mathrm{poly}(n,t)$ modes and a rounding precision depending on $t$. Writing $\mu_{n,t}$ for the distribution of $a$, this gives
\begin{equation}
J^{\mathrm{BS}}_{n,t}(a,S):=\mu_{n,t}(a)\,p_{V(a)}(S),
\end{equation}
i.e. a random interferometer together with one of its outcomes.
The family is efficiently quantumly generable: draw and round $A$ classically, program $V(a)$, and run boson sampling.

\begin{theorem}[BS: generation hardness]
\label{thm:joint-bs-gpe}
If classical circuits of size $\mathrm{poly}(n,t)$ generate $J^{\mathrm{BS}}_{n,t}$ to accuracy $1/t$ for all sufficiently large n and t, then $|\mathrm{GPE}|^2_\pm\in\mathsf{Heur}(\mathsf{FBPP}^{\mathsf{NP}^{\mathsf{NP}}})/\mathsf{poly}$.
If, in addition, the permanent-of-Gaussians and permanent anticoncentration conjectures~\cite{aaronson2011computational} hold, then the polynomial hierarchy collapses to its fourth~\footnote{Results from \cite{marshall2025second} can likely be used to reduce the level of collapse by 1 for both IQP and boson sampling, but we leave this for future work.} level.
\end{theorem}

In words, a classical generator for $J^{\mathrm{BS}}$ would allow us to solve $|\mathrm{GPE}|^2_\pm$ with an $\mathsf{NP}^{\mathsf{NP}}$ oracle, which would collapse the polynomial hierarchy under the conjectures
of~\cite{aaronson2011computational}. Lemma~\ref{lem:singleton} needs a single sequence, so we list all pairs $(n,t)$ as
$J^{\mathrm{BS}}_L:=J^{\mathrm{BS}}_{n,t}$ with $L=1+\langle n,t\rangle$, for an efficiently invertible pairing function such as Cantor's. This sequence remains efficiently quantumly generable.
Since $L>t$, accuracy $1/L$ is stronger than accuracy $1/t$, so classical circuits generating $\{J^{\mathrm{BS}}_L\}_L$ to accuracy $1/L$ would satisfy the assumption of Theorem~\ref{thm:joint-bs-gpe}.
Hence, under these conjectures and assuming that the polynomial hierarchy is infinite, $\{J^{\mathrm{BS}}_L\}_L$ is not
efficiently classically generable to accuracy $1/L$. The proof and remaining details are given in Appendix~\ref{app:bs}.

In summary, each of the three families is efficiently quantumly generable, but not
efficiently classically generable to some inverse-polynomial accuracy under respective assumptions.
By Lemma~\ref{lem:singleton}, the corresponding singleton concept classes therefore exhibit generative learning separations.

\subsection{Beyond the singleton separations}\label{sec:beyond-singleton}
In the singleton case, however, nothing is learned from data. One simple way to extend Lemma~\ref{lem:singleton} to richer concept classes, where the learning procedure is not trivial, is to keep a single hard sequence of concepts as the source of classical hardness and require every concept to be efficiently samplable on a quantum computer from its specification.
Fixing the identified specification then yields a generator for that concept.
We write $\{D_n\}_n\in\mathcal{D}$ if $D_n\in\mathcal{D}_n$ for all $n$.

\begin{definition}[Quantum distributional concept class]
\label{def:quantumclass}
We call a distributional concept class $\mathcal{D}=\{\mathcal{D}_n\}_n$ \emph{quantum} if
\begin{enumerate}
\item its concepts are \emph{efficiently quantumly samplable}: there is a
quantum algorithm that, given $n$, $\varepsilon\in(0,1)$ and the specification
of any $D_n\in\mathcal{D}_n$, runs in time $\mathrm{poly}(n,1/\varepsilon)$ and
outputs a sample from a distribution $\varepsilon$-close to $D_n$ in total
variation; and
\item some $\{D_n^\star\}_n\in\mathcal{D}$ is not efficiently classically
generable to accuracy $\varepsilon_0$, for some
$\varepsilon_0\in\Omega(1/\mathrm{poly}(n))$.
\end{enumerate}
\end{definition}

In particular, the singleton classes of Lemma~\ref{lem:singleton} are quantum.
For quantum classes with more than one concept, classical identification suffices to establish separation.

\begin{corollary}[CC/CQ separations]
\label{cor:cccq}
Let $\mathcal{D}$ be a quantum distributional concept class, and suppose there
is an efficient classical algorithm that, given
$\mathrm{poly}(n,1/\varepsilon,1/\delta)$ samples from any
$D_n\in\mathcal{D}_n$, outputs the specification of some
$\tilde D_n\in\mathcal{D}_n$ with
$\lVert\tilde D_n-D_n\rVert_{\mathrm{TV}}\le\varepsilon$, with probability at
least $1-\delta$. Then $\mathcal{D}$ exhibits a proper CC/CQ separation.
\end{corollary}

\begin{proof}
Run the classical identifier at accuracy $\varepsilon/2$, and output the generator from condition~1 of Definition~\ref{def:quantumclass}, run on the returned specification at accuracy $\varepsilon/2$.
With probability at least $1-\delta$, this generator lies in the concept class and is $\varepsilon$-close to the target, so $\mathcal{D}\in\mathrm{CQ}$.
Applying the argument in the proof of Lemma~\ref{lem:singleton} to the hard sequence $\{D_n^\star\}_n\in\mathcal{D}$ shows that $\mathcal{D}\notin\mathrm{CC}$.
\end{proof}

After Corollary~\ref{cor:cccq}, one might expect that any classically hard sampling problem $\{D_x\}_x\in\SampBQP$ directly yields a learning separation for the concept class $\mathcal{D}_n=\{D_x:|x|=n\}$, whose concepts are specified by the input $x$ of the sampling problem, e.g. a circuit description.
This does not follow, for two reasons.
First, a learner receives samples from $D_x$, not $x$ itself, so membership in $\SampBQP$ does not make the class quantumly learnable: the learner must first \emph{identify} a suitable specification from data, which may be hard even for a quantum computer. 
Second, classical hardness of the sampling problem does not imply classical hardness of learning.
Sampling hardness rules out an efficient uniform classical algorithm
that can sample from every target circuit given its description alone.
A classical learner, instead, may use training samples to construct a generator
tailored to the target distribution.
The singleton classes avoid both issues: there is nothing to identify, and the hard sequence is built in.  Corollary~\ref{cor:cccq} extends them to classes whose identification is classically easy, and in
Section~\ref{subsec:tcdq-embedding} we show that TCDQ models contain such hard sequences at suitable parameter settings.

\section{Identification separation}\label{sec:identification}
In the gen-PAC framework, the learner must both output the specification of a generator and run it.
In this section we isolate the first half: the learner is asked only to return the specification of a quantum generator, but is not required to generate new samples from it.
We ask if this step alone can be classically intractable and in which scenarios.
Identification-based separations already appear in~\cite{Sweke_2021}.
Their concepts are generated by \emph{classical} circuits whose specification is hidden behind a pseudorandom function that is classically secure but quantumly breakable.
Once the correct circuit is in hand, sampling from it is classically efficient: the entire difficulty lies in determining \emph{which} circuit it is. This is a CC/QC separation example.
We suggest considering an identification separation in a proper learning regime for distributional concept classes that are genuinely quantum, i.e.\ that contain concepts which no polynomial-size classical circuit can approximately sample.
Note that in generative modeling, as in supervised learning \cite{gyurik2023exponential}, no separation for the identification task is possible unless we restrict the hypothesis class. In fact, a classical learner could store the dataset and run the quantum learner as we show in~\cref{lem:cq-qq}.
Therefore, in order to study learning separation for the identification task, we have to limit the hypothesis class. One common choice is to consider proper learning.
It is also the regime of practical interest, in which one fits a generator from a prescribed family.
The separations we obtain are accordingly of CC/QQ rather than CC/QC type: the generator cannot be handed to a classical device, and the label must be recovered over concepts (generators) that only a quantum computer can realize.

We first establish existence with the simplest construction, which exhibits the desired identification separations in the proper PAC setting as in~\cref{def:proper-gen-PAC-learnability}.
Thus, an identification algorithm here is an algorithm $\mathcal{A}$ that is defined as follows. The input is a dataset $T=\{z_l\}_{l=1}^{N}$ with $N=\mathrm{poly}(n, 1/\varepsilon, 1/\delta)$, error parameter $\delta>0$ and a random string $r$. 
For every $\alpha \in S_n$, if $T\sim\bigl(D_n^{\alpha}\bigr)^{\otimes N}$, then the output is a label $\tilde\alpha=\mathcal{A}(T, \varepsilon, \delta, r)$ with $\Pr_{r, T}(\bigl\lVert D_n^{\tilde\alpha}-D_n^{\alpha}\bigr\rVert_{\TV} \leq \varepsilon)\ge 1-\delta$.
\begin{lemma}[Existence of an identification separation]
\label{thm:ident-exists}
Unless $\BQP \subseteq \Ppoly$ and $(\BQP, \Unif) \subseteq \HeurPsNPpoly$, there exists a genuinely quantum distributional concept class $\mathcal{D}=\{\mathcal{D}_n\}_n$, $\mathcal{D}_n=\{\mathcal{D}_n^{\alpha}\}_{\alpha\in S_n}$ with $|S_n|=2^{n+1}$, that exhibits identification separation.
More precisely, there is an efficient quantum identification algorithm for $\mathcal{D}$, but no efficient classical one.
An identification algorithm here is an algorithm $\mathcal{A}$ that defined as follows. The input is a dataset $T=\{z_l\}_{l=1}^{N}$ with $N=\mathrm{poly}(n, 1/\varepsilon, 1/\delta)$, error parameter $\delta>0$ and a random string $r$. 
For every $\alpha \in S_n$, if $T\sim\bigl(D_n^{\alpha}\bigr)^{\otimes N}$, then the output is a label $\tilde\alpha=\mathcal{A}(T, \varepsilon, \delta, r)$ with $\Pr_{r, T}(\bigl\lVert D_n^{\tilde\alpha}-D_n^{\alpha}\bigr\rVert_{\TV} \leq \varepsilon)\ge 1-\delta$.
\end{lemma}
\begin{proof}
    Let $\mathcal{L} \in \BQP$ with characteristic functions $\{f_n\}_n$, and let $D^f_n$ be $\BQP$-labeled probability distribution, i.e. the components specified as $D^f_n(x, y) := U_{\mathcal L_P}(x) \mathbf{1}_{\{y = f_n(x)\}}$. Let the concept label $\alpha := (w, b)$.
    Consider the distributional concept class $\mathcal{D}_n := \big\{D_n^{w,b}\big\}_{w\in\bit^n,\, b\in\bit}$, where each concept is
    \begin{equation}\label{eq: product distribution}
        D_n^{w,b} := \delta_{\left(w, b \oplus f_n(w)\right)} \otimes D_n^{f}.
    \end{equation}
   This distributional concept class satisfies \cref{def:quantumclass} unless $(\BQP, \Unif) \subseteq \HeurPsNPpoly$. We can show it by contradiction. Fix any sequence of labels, say $(w_n,b_n) = (0^n,0)$, and put $\mathcal{D}_n^{\star} := \mathcal{D}_n^{w_n,b_n}$. Suppose a non-uniform family of polynomial-size classical circuits $\{C_n\}$ satisfies $\|D_n^{\star}- D_{C_n}\|_{\TV}\le\varepsilon_0$. Let $C'_n$ be $C_n$ followed by the projection onto the last two registers, then $\|D_n^f- D_{C'_n}\|_{\TV}\le\varepsilon_0$, contradicting~\cref {lem:nonunif}.

    (1) We have an efficient quantum identification algorithm that outputs the label exactly. We read off $(w,s)$ from the single sample of the dataset. Let $\{Q_n\}_n$ be a polynomial-size quantum circuit family deciding $\mathcal{L}$ with error $\le 1/3$. Run $Q_n$ on $w$ with $\mathcal{O}(\log(1/\delta))$ times and let $\hat{b}$ be the majority outcome, output the label $(w, s\oplus\hat{b})$. With probability at least $1-\delta$, the predicted label equals the true label $(w, s \oplus f_n(w))$.
    
    (2) Notice, that $\|D_n^{w,b}-D_n^{w',b'}\|_{\TV} = 1$ for $(w,b)\neq(w',b')$, which forces the identifier to return the label exactly. Assume there exists an efficient classical identification algorithm with $\delta = \frac{1}{3}$. Given $w$, and classical advice consisting of pairs $(x_i,f_n(x_i))$ which do not depend on $w$, form $T=\{(w,0,x_i,f_n(x_i))\}_{i\le N}$. This is distributed as $(D_n^{w,f_n(w)})^{\otimes N}$, so the algorithm returns $(w,f_n(w))$ and the second coordinate gives $f_n(w)$ with probability $\ge\tfrac23$. Since the advice does not depend on $w$, taking the majority over $\mathcal{O}(n)$ independent advice strings and a union bound over the $2^n$ inputs fixes one polynomial-size advice string correct for all $w$, giving $\BQP\subseteq\Ppoly$.
\end{proof} 
The construction suggested in the proof has concepts with a product structure, which decouples two sources of hardness. 
The identification problem is hidden in the first term in the product, which is evaluation of a $\BQP$-hard function at a single point from the dataset. 
The role of the second term in the product is to make the concept classically non-generable. The purpose of overall construction is to show a proper identification separation
for a genuinely quantum distributional concept class, and to locate the two ingredients any
construction needs: concepts that are classically hard to generate, so
that replaying data is not a learner, and a label that is classically hard to identify.

\begin{remark}[Alternative constructions]
The second factor $D_n^f$ in~\cref{eq: product distribution} can be replaced by any efficiently quantumly generable family $\{J_n\}_n$ that is not efficiently classically generable to some inverse-polynomial accuracy.
The proof of~\cref{thm:ident-exists} carries over directly: generation hardness follows by projection onto the second factor, while identification hardness follows from the same reduction, with samples from $J_n$ provided as classical advice independently
of $w$.
In particular, under the respective hardness
assumptions of~\cref{thm:iqp-joint} and~\cref{thm:joint-bs-gpe}, together with $\mathsf{BQP}\not\subseteq\mathsf{P/poly}$, we obtain analogous identification separations using the hard-to-generate families arising from IQP sampling and boson sampling.
\end{remark}

In a genuine learning problem, no individual sample reveals the distributional concept label.
Is there a distributional concept class exhibiting an identification separation in which the quantum learner needs the whole dataset?
We can give a positive answer at the price of a stronger complexity-theoretic assumption and a more restrictive definition of an identification algorithm, which requires a notion of \emph{dataset consistency}.
That is, given a dataset $T$ and a concept labeled by $\alpha$, verify whether $T$ could have been produced by this concept.
We restrict attention to classes whose support carries the information about the concept:
\begin{equation}\label{eq: BQP-hidden concept class}
    \mathcal D_n = \left\{
\mathcal D_n^\alpha(x,u,y)
:= U_{\mathcal L_P}(x) U_n^\times(u)
\mathbf 1\{y=f_n(x)\oplus(\alpha\cdot u)\}
\right\}_{\alpha\in\{0,1\}^n},
\end{equation}
where $\mathcal{L}_P\in\PromiseBQP$ has characteristic functions $\{f_n\}_n$,
$U_{\mathcal{L}_P}$ is uniform over the promise set and $U_n^\times$ is uniform over
$\{0,1\}^n\setminus\{0^n\}$. 
For this concept class, we can formally define support-based dataset consistency and related admissibility notions.
\begin{definition}[Dataset (in)consistency and admissibility]\label{def:consistency}
Let $\mathcal{D}_n = \{D^\alpha_n\}_{\alpha\in S_n}$ and $T=\{z_l\}_{l=1}^N$. 
For $\alpha\in S_n$, we say that $T$ is \emph{consistent} with $\alpha$ if $z_l \in \mathrm{supp}(D^\alpha_n)$ for all $l$.
$T$ is \emph{inconsistent with $\alpha$} if $z_l \notin \mathrm{supp}(D^\alpha_n)$ for all $l$. We call $T$ \emph{admissible} if $z_l\in\bigcup_{\alpha\in S_n}\supp(D^{\alpha}_n)$ for every $l\in[N]$.
\end{definition}

All distributional concepts share the marginal $(x,u)$ and differ only in the deterministic $y$, so membership in the support is checkable point by point. With consistency in place, we formally state what we require from an identification algorithm. 
\begin{definition}[Approximately correct identification algorithm]
\label{def:ident algo}
Assume a proper gen-PAC setting. Consider a distributional concept class
$\mathcal{D}=\{\mathcal{D}_n\}_{n\in\mathbb{N}}$ with
$\mathcal{D}_n=\{D_n^{\alpha}\}_{\alpha\in S_n}$.
An \emph{approximately correct identification} algorithm is a (randomized)
algorithm $\mathcal{A}$ that, given as input a dataset $T=\{z_i\}_{i=1}^{N}$ with
$N=\poly(n,1/\varepsilon,1/\delta)$ samples, error parameters $\varepsilon,\delta>0$
and a random string $r$, satisfies the following conditions for some thresholds $\varepsilon_1,\varepsilon_2\in\Omega\bigl(\tfrac{1}{\poly(n)}\bigr)$ and every $\alpha \in S_n$:
\begin{enumerate}
  \item If $T \sim (\mathcal{D}_n^{\alpha})^{\otimes N}$, the output $\tilde\alpha=\mathcal{A}(T,\varepsilon,\delta,r)$ satisfies $\Pr_{T,r}\Bigl[\bigl\lVert D_n^{\tilde\alpha}-D_n^{\alpha}\bigr\rVert_{\TV} \le\varepsilon\Bigr]\geq 1-\delta$.
  The probability is taken over the draw of $T$ and the internal randomness $r$.

  \item No totally wrong answer. 
  If $T$ is admissible and inconsistent with $\alpha$, then for all $\varepsilon\le\varepsilon_1$ and all $r$, we have $\mathcal{A}(T,\varepsilon,\delta,r) \neq \alpha$.

  \item Valid datasets have a good run.
  If $T$ is consistent with $\alpha$, and its sample are distinct, then for all $\varepsilon\le\varepsilon_2$ there exists $r$ such that $\mathcal{A}(T,\varepsilon,\delta,r)=\tilde\alpha$ with $\bigl\lVert D_n^{\tilde\alpha}-D_n^{\alpha}\bigr\rVert_{\TV}\leq 1/3$.
\end{enumerate}
For quantum identification algorithms, the internal
randomness $r$ includes quantum measurement outcomes.
In this case, Condition~2 is relaxed to require
$\Pr_r[A(T,\varepsilon,\delta,r)\neq\alpha]\geq 1-\delta/4$.
\end{definition}

The algorithm only outputs a label and is never asked to run the corresponding generator. 
Conditions~2 and~3 impose additional guarantees beyond the standard PAC requirement. 
We now state the separation result for the distributional class suggested above: there exists an efficient quantum identification algorithm, whereas an efficient classical one would place $\BQP$ within a fixed level of the polynomial hierarchy, heuristically.
\begin{theorem}[Identification learning separations]\label{thm:identification}
    For distributional concept class, specified by~\cref{eq: BQP-hidden concept class} there exist efficient quantum identification algorithm as in~\cref{def:ident algo}, but there exist no efficient classical one, unless $(\mathcal{L}_P,U_{\mathcal{L}_P})\in {\HeurBPPsNP}^{\NP^{\NP}}$, where $\mathcal{L}_P\in\PromiseBQP$, $U_{\mathcal{L}_P}$ is uniform over the promise set. 
\end{theorem}
The proof is given in the Appendix.
We note that both distributional concept classes in this section are deliberately restricted in design so that identification hardness can be established rigorously.
(1) In both constructions, we reveal the specification of the underlying $\BQP$-hard function that is present in the corresponding distributional concept class definitions to the identification algorithm.
For the stronger setting in which the learner receives only the generator circuits, we can show the existence of an efficient quantum identification algorithm for the modified second concept class.
Indeed, if each generator candidate differs by a constant gap in an efficiently computable statistic, we calculate it for each candidate circuit and match it against the data.
However, the classical hardness without knowledge of the underlying $\BQP$-hard function remains blocked.
(2) Unlike the first construction, where a single sample already determines the label, in the second construction
our definition of identification algorithm carries two additional conditions, based on a support-based notion of dataset consistency.
This notion becomes vacuous for classes of full support, in particular for concepts with a genuinely stochastic response, where every dataset is consistent with every concept.
Extending identification hardness to such classes would require a different notion of consistency and new proof techniques.
(3) Finally, the identification separations established in this section do not directly address the train-on-classical, deploy-on-quantum paradigm, where identification is intended to be classically efficient and the training objective is to approximate the target distribution in the MMD metric rather than in total variation. In the next section, we investigate the computational hardness of such models under different notions of approximation and in different access regimes.

\section{Train-on-classical, deploy-on-quantum}
\label{sec:tcdq}

In this section, we consider the train-on-classical, deploy-on-quantum (TCDQ) paradigm, in which a generative model is trained entirely classically and requires quantum hardware to obtain new samples only.
It is important to note that the same classical training capacities imply
that one can also benchmark the trained generator classically by estimating the expected value of a specified score $f$ on its outputs. For example, if $f(x)=\sum_{S\in\mathcal L}c_S\chi_S(x)$ is an explicitly given sum of parities, then
$\mathbb E_{x\sim D_{C_\theta}}f(x)=\sum_{S\in\mathcal L}c_S\mu_{D_{C_\theta}}(S)$,
where $\chi_S(x)=(-1)^{\sum_{i\in S}x_i}$ and $\mu_D(S)=\mathbb E_{x\sim D}\chi_S(x)$. The same moment estimators used in training thus give an efficient additive estimate whenever both $|\mathcal L|$ and $\sum_S|c_S|$ are polynomially bounded. For more details on notions of benchmarkability, see \cite{dunjko2026note}.
In the following, we first describe their training and deployment procedures and examine whether the learning separations established above transfer to these architectures via an embedding of hard distributions.
We then turn to parity moment matching, the tractable criterion underlying their classical training and classical benchmarking.
Although empirical resampling already satisfies this criterion when sufficiently many target samples are available, deployment presents a different question: given only the trained circuit description, can a classical algorithm construct a sampler reproducing its moments\footnote{The output distribution of a trained quantum generator may differ
substantially from the empirical distribution of the training data.
We take the output distribution as the target for spoofing and ask
whether a classical algorithm can use the circuit description alone
to construct a sampler with matching parity moments. }?
We identify a regime in which efficient classical spoofing of parity moments, and so classically accessible benchmark and loss functions, is provably possible, then discuss the complexity of the general task and why classical hardness remains an open possibility. More on types of `spoofing' approaches relevant to this discussion can be found in \cite{dunjko2026note}.

\subsection{Framework and models}
\label{subsec:tcdq-framework}
The TCDQ paradigm uses classical hardware to train a generative model and quantum hardware to generate samples from the trained model.
The classical algorithm uses the training data to optimize the model parameters and outputs a classical description of the resulting quantum generator.
We then use this description to execute the trained generator on a quantum device to produce samples.
We consider two model families that support this approach: IQP quantum circuit Born Machines and Boson Sampling Born Machines.

\begin{definition}[IQP quantum circuit Born machine]
\label{def:iqp-qcbm}
An instantaneous quantum polynomial-time quantum circuit Born machine (IQP-QCBM) is a quantum generative model on $n$ qubits with parameterized circuit $C_{\theta} = H^{\otimes n} D_{\theta} H^{\otimes n}$ with $D_{\theta} = \prod_{j=1} e^{\mathrm{i}\theta_j Z^{g_j}}$, where $H$ is the Hadamard gate, $\theta_j \in [0,2\pi)$ are trainable parameters, and each $g_j \in \{0,1\}^n$ specifies
a Pauli-$Z$ string $Z^{g_j} = \bigotimes_{k=1}^{n} Z^{(g_j)_k}$.
Starting from $|0\rangle^{\otimes n}$, the circuit prepares $|\psi_\theta\rangle = C_{\theta}|0\rangle^{\otimes n}$.
Measurement in the computational basis generates bitstrings
$x \in \{0,1\}^n$ according to the Born-rule distribution $D_{C_\theta}(x) = |\langle x|\psi_\theta\rangle|^2$.
\end{definition}

\begin{definition}[Boson Sampling Born Machine]
\label{def:bsbm}
A Boson Sampling Born Machine (BSBM) is quantum generative model on $k$ photons and $m$ modes with a parametrized linear optical network $C_{\theta} \in\mathbb{C}^{m\times k}$, which is isometry. Its columns describe the transformation of the occupied input modes for the fixed input $|1\rangle^{\otimes k} |0\rangle^{\otimes(m-k)}$.
Photon-number measurements, conditioned on collision-free
outcomes, generate samples from $\left\{x\in\{0,1\}^m:\sum_{j=1}^m x_j=k\right\}$ according to $D_{C_\theta}(x) = \left|\operatorname{Per} \bigl(C_{\theta}[{J,:}]\bigr)\right|^2$, where $J =\{j:x_j=1\}$ selects the occupied output rows,
$\operatorname{Per}$ denotes the matrix permanent.
\end{definition}

The training objective considered for both models is the maximum mean discrepancy, defined as follows.
\begin{definition}[Maximum Mean Discrepancy]
\label{def:mmd}
Let $P,Q$ be probability distributions on $\mathcal{X}$,
and let $k$ be positive-definite kernel with
reproducing kernel Hilbert space $\mathcal{H}_k$.
The maximum mean discrepancy (MMD) is $\operatorname{MMD}_k(P,Q) := \sup_{\substack{
        f\in\mathcal{H}_k,
        \|f\|_{\mathcal{H}_k}\le 1}}
    \left|
        \mathbb{E}_{x\sim P}[f(x)]
        - \mathbb{E}_{y\sim Q}[f(y)]
    \right|$.
Moreover, for a bounded kernel, i.e. $|k(x,y)|\leq 1$ for all $x, y$, and stationary kernel i.e. $k(x,y)=\psi(x\oplus y)$ on $\{0,1\}^n$, the squared MMD admits the representation
\begin{equation}\label{def:MMD}
    \operatorname{MMD}_k^2(P,Q)
    =
    \mathbb{E}_{S\sim G}
    \left[
        \left(
            \mu_P(S)-\mu_Q(S)
        \right)^2
    \right].
\end{equation}
Here, $G$ is the probability distribution on subsets of $[n]$ given by the Fourier coefficients of $\psi$, and $\mu_R(S) := \mathbb{E}_{x\sim R} \left[(-1)^{\sum_{i\in S}x_i}\right]$ denotes the parity moment of $R$ associated with $S$.
\end{definition}

At the training stage, we use the squared MMD from~\cref{def:MMD} to compare the empirical distribution $\widehat D_T$ with the model distribution $D_{C_\theta}$.
The empirical parity moments are computed directly from the dataset.
For the IQP-QCBM and BSBM models considered here, the model parity moments can also be estimated classically to inverse-polynomial
additive accuracy~\cite{nest2009simulating,kurkin2026universality}.
Provided that $G$ can be sampled efficiently, the loss can therefore be estimated classically without executing the generator.
Using the corresponding moment derivative estimators and the chain rule, its gradients can likewise be estimated efficiently.
This allows the optimization loop to run entirely on classical hardware.

At deployment, the trained generator $C_\theta$ is executed on quantum hardware to produce samples $x\sim D_{C_\theta}$.
The potential computational advantage lies in this generation step.
Under standard complexity-theoretic conjectures, these model families contain distributions that cannot be sampled efficiently on a classical computer within small total variation distance \cite{bremner2016average,aaronson2011computational}.
However, these sampling-hardness results alone do not settle two further important questions about the TCDQ paradigm.
First, can these architectures exhibit a learning separation?
Second, is quantum execution still necessary if deployment is evaluated using a weaker criterion, such as parity moment matching, rather than total variation distance?
We examine these questions in the following subsections.

\subsection{Learning separations in TCDQ}
\label{subsec:tcdq-embedding}

We now ask whether the learning separations of Section~\ref{sec:generation} can be realized by TCDQ models.
By Lemma~\ref{lem:singleton}, it suffices that the target concept class contains a distribution coming from a classically trainable model family whose outputs are not efficiently classically generable.
By~\cref{cor:cccq}, the separation then extends to subclasses of such models whose optimal parameters can be identified classically from data. 

\paragraph{IQP-QCBM.} By Remark~\ref{rem:iqp-single}, $J^{\mathrm{IQP}}_n$ is obtained from the output distribution of a single IQP circuit on $n+2d$ qubits by discarding some output bits, and the diagonal gates of this circuit act on
at most four qubits. The circuit is therefore an IQP-QCBM at a fixed parameter setting.
Its output distribution is at least as hard to generate classically as $J^{\mathrm{IQP}}_n$, so under the assumptions of Theorem~\ref{thm:iqp-joint}, IQP-QCBMs contain distributions that are not efficiently classically generable, while remaining classically trainable.

\paragraph{BSBM.} A BSBM samples from a single interferometer, whereas
$J_n^{\mathrm{BS}}$ also outputs a random interferometer.
We therefore let the model draw its interferometer at random and record it.

\begin{definition}[Randomized BSBM]
\label{def:rbsbm}
Let $\{\mathrm{BS}(\theta)\}_{\theta\in\Theta_n}$ be a BSBM family, and let $\{\nu_\phi\}_\phi$ be a parametrized family of classically samplable distributions over $\Theta_n$. 
The randomized BSBM generative model $\{\mathrm{RBS}(\phi)\}_{\phi\in\Phi_n}$ outputs the pair $(\theta,S)$, where
$\theta\sim\nu_\phi$ and $S\sim D_{\mathrm{BS}(\theta)}$, so the model output distribution is $P_\phi(\theta,S):=\nu_\phi(\theta)D_{\mathrm{BS}(\theta)}(S)$.
\end{definition}

This modification preserves efficient classical training with respect to the MMD loss.
For a frequency $a=(a_1,a_2)$, with $a_1$ indexing bits of $\theta$ and $a_2$ bits of $S$, the parity moments factor as
\begin{equation}
\mu_{P_\phi}(a)=\mathbb{E}_{\theta\sim\nu_\phi}\big[(-1)^{a_1\cdot\theta}\,\mu_{\mathrm{BS}(\theta)}(a_2)\big],
\end{equation}
so sampling $\theta$ classically and estimating each $\mu_{\mathrm{BS}(\theta)}(a_2)$ classically~\cite{kurkin2026universality} gives an additive-error estimate of $\mu_{P_\phi}(a)$, and hence of the MMD loss, in polynomial time.
The hard distribution is reached at a single parameter setting: if $\nu_0$ is the distribution $\mu_{n,t}$ of the rounded Haar-random labels, then $P_0=J^{\mathrm{BS}}_{n,t}$, which is classically hard to generate
by Theorem~\ref{thm:joint-bs-gpe}.
Recording $\theta$ as part of the output is essential to the reduction.

\paragraph{$\BQP$-labeled distribution embedding.}
Another family of distributions with a classical generation obstruction is given by the $\BQP$-labeled distributions of~\cref{lem:nonunif}. Can such distributions be embedded into, for instance, the IQP-QCBM model? We would need IQP circuits $\{C_n\}_n$ with polynomial-size descriptions that, up to a sufficiently small inverse-polynomial error in total variation, sample solved instances of an average-case hard problem: pairs $(x,f_n(x))$ with $x\sim\Unif$, where $f_n$ is the characteristic function of some $\mathcal{L}\in\BQP$ with $(\mathcal{L},\Unif)\notin\HeurPsNPpoly$.
The size restriction is essential: IQP-QCBMs with hidden qubits are universal for distributions on $n$ bits~\cite{kurkin2025universality}, but in general only with descriptions of exponential size.
The following lemma gives a partial answer.
\begin{lemma}[IQP embedding of a $\BQP$-hard function]
\label{lem:embeddable}
Let $\mathcal{L}\in\BQP$ have characteristic functions $\{f_n\}_n$. There exist $q(n)=\poly(n)$ and a family of polynomial-size IQP circuits $\{C_n\}_n$ with output registers $(X,R,Y)\in\{0,1\}^n\times\{0,1\}^{q(n)}\times\{0,1\}$, such that the marginal of $D_{C_n}$ on $(X,R)$ is uniform and, conditioned on $R=0^{q(n)}$, the output $Y = F_n(X, R)$ decides $\mathcal{L}$ on input $X$. In particular, sampling $Y$ conditioned on $(X,R)=(x,r)$ for every input $(x,r)$ is at least as hard as deciding $\mathcal{L}$.
\end{lemma}

The proof arises from a measurement-based implementation of the quantum circuit that decides $\mathcal L$, in
which the measurement branch $r$ is treated as part of the input: on the branch
$R=0^{q(n)}$ the output equals $f_n(x)$ with probability at least
$2/3$, while on the other branches it may differ. \Cref{lem:nonunif} instead requires a function that
is hard on average over uniform inputs, which $F_n$ need not be. Whether some
$\mathcal{L}\in\BQP$ with $(\mathcal{L},\Unif)\notin\HeurPsNPpoly$ admits a
polynomial-size IQP embedding of $D^{f_n}$ remains open.

\subsection{Moment matching criterion and empirical resampling}\label{sec: resempling}
Classical training only certifies agreement with the data on polynomially many parity moments, whereas the hardness at deployment concerns the full output distribution in total variation, a much stronger requirement that is generally
not efficiently verifiable.
We therefore ask what changes if total variation is replaced by parity moment matching criteria.

\begin{definition}[Parity moment-matching]\label{def:moment-criterion}
For $S\subseteq[n]$ let denote $\chi_S(x):= \prod_{i\in S}(-1)^{x_i}$, and let define $\mu_D(S)\;:=\;\E_{x\sim D}\bigl[\chi_S(x)\bigr]$ the corresponding parity moment of a distribution $D$ on $\bit^n$.
Let $\mathcal S^n=(S_1,\ldots,S_m)$, with $S_j\subseteq[n]$ and $m=\operatorname{poly}(n)$. For distributions $P,Q$ on $\{0,1\}^n$, we consider:
\begin{itemize}
    \item[(a)] Average parity moment matching on the list $\mathcal S^n$:
    \begin{equation}
        \Delta_{\mathcal S^n}^{\mathrm{avg}}(P,Q) := \frac1m\sum_{j=1}^{m} \left|\mu_P(S_j)-\mu_Q(S_j)\right|;
    \end{equation}
    \item[(b)] Maximum parity moment matching on the list $\mathcal S^n$:
    \begin{equation}
        \Delta_{\mathcal S^n}^{\mathrm{max}}(P,Q) := \max_{1\leq j\leq m} \left|\mu_P(S_j)-\mu_Q(S_j)\right|;
    \end{equation}
    \item[(c)] All-parity moment matching:
    \begin{equation}
        \Delta_n^{\mathrm{all}}(P,Q)
    := \max_{S_j\subseteq[n]} \left|\mu_P(S_j)-\mu_Q(S_j)\right|.
    \end{equation}
\end{itemize}
We say that $P$ and $Q$ match moments to accuracy $\varepsilon$ under a given criterion if the corresponding discrepancy is at most $\varepsilon$.
The first two criteria concern the supplied list $\mathcal S^n$, whereas the third requires simultaneous agreement over all parity moments.
We specify which criterion is used in each statement.
\end{definition}

\begin{remark}[Relation to MMD]\label{rem:moment-mmd}
The three moment-matching criteria imply MMD guarantees.
Stationary kernels with $k(x,x) = 1$ admit a
spectral representation $k(x,y) = \sum_{S\subseteq[n]} G(S) \chi_S(x)\chi_S(y)$ with $G(S)\geq 0$ and $\sum_{S} G(S)\leq 1$.
Therefore
\begin{equation}
    \MMD_k^2(P,Q) = \sum_{S\subseteq[n]}G(S)\bigl(\mu_P(S)-\mu_Q(S)\bigr)^2
\end{equation}
If the spectral measure $G$ is supported on the listed parities, then $\MMD_k(P,Q)\leq \Delta_{\mathcal S^n}^{\mathrm{max}}(P,Q)$.
Thus, maximum moment matching to accuracy $\varepsilon$ implies MMD matching to accuracy $\varepsilon$ for every such kernel.
For all-parity moment matching to accuracy $\varepsilon$ implies MMD matching to accuracy $\varepsilon$ for every normalized stationary kernel on $\{0,1\}^n$.
For average moment matching, consider the kernel with uniform
spectral weights $k_{\mathcal S^n}(x,y)=\frac{1}{m}\sum_{j=1}^{m}
\chi_{S_j}(x)\chi_{S_j}(y)$, then $\MMD_{k_{\mathcal S^n}}^2(P,Q)
\leq 2\Delta_{\mathcal S^n}^{\mathrm{avg}}(P,Q)$.
\end{remark}

When learning from data, parity moment matching can be achieved by a simple classical procedure, provided the learner is not restricted to a prescribed model class.
The learner stores the observed samples and, for each requested output, returns one chosen uniformly at random.
The resulting sampler follows the empirical distribution, whose parity moments approximate those of the underlying target distribution.

\begin{lemma}[Moment matching by empirical resampling]
\label{lem:empirical-moment-matching}
Let $D$ be a distribution on $\{0,1\}^n$, and let
$T=(x_1,\ldots,x_N)$ consist of independent samples
from $D$. For every $\varepsilon,\delta\in(0,1)$,
a sample size
\begin{equation}
    N=\mathcal{O}\left( \varepsilon^{-2} \bigl(n+\log(1/\delta)\bigr)\right)
\end{equation}
suffices to ensure $\Pr_T \left[\Delta_n^{\mathrm{all}}(\widehat D_T,D)\leq\varepsilon\right]\geq1-\delta$, where $\widehat D_T$ denotes the empirical distribution.
A classical sampler for $\widehat D_T$ can be constructed
in time $O(Nn)$ and generates each output by selecting
an element of $T$ uniformly at random.
\end{lemma}

\begin{proof}
For any fixed $S\subseteq[n]$, $\mu_{\widehat D_T}(S) =\frac1N\sum_{i=1}^{N}\chi_S(x_i)$ is an average of independent $\{-1,+1\}$-valued random variables with mean $\mu_D(S)$.
Hoeffding's inequality and a union bound over all $2^n$ parities give
\begin{equation}
    \Pr_T\left[
        \Delta_n^{\mathrm{all}}(\widehat D_T,D)
        >\varepsilon
    \right]
    \leq 2^{n+1}e^{-N\varepsilon^2/2}.
\end{equation}
Taking $N\geq2\varepsilon^{-2}((n+1)\log 2+\log(1/\delta))$ makes this probability at most $\delta$.
\end{proof}
This result guarantees agreement with the target distribution in all parity moments.
The empirical-resampling guarantee raises a question for both classical and quantum generative modeling: why train a model if
resampling the data already satisfies the moment-matching criterion?
The key distinction is between fitting the training data and learning the underlying distribution.
Moment matching alone is insufficient as a benchmark for generative modeling, its role is instead to provide a tractable surrogate objective for training.
Ideally, a generative model should produce new samples from a distribution close to the ground truth.
Empirical resampling provides no such guarantee: although the parity moments ideally match the target distribution, its output distribution can remain far from the underlying distribution in a strong sense, e.g., total variation.
Capturing the target distribution requires additional structural assumptions.
The \emph{inductive bias} of a generator hypothesis class may help by favoring distributions that capture structure beyond the observed samples.

If the target lies in the hypothesis class, this can make a trained model strictly more informative than the dataset it was trained on. As a minimal illustration, suppose the target is one of two known candidates whose values of a single parity moment differ by a constant gap.
A dataset of size $N\in\mathcal O(\log(1/\delta))$ then identifies the correct candidate with probability at least $1-\delta$, and executing it reproduces the target exactly, so all its moments are matched with no error.
Simple empirical resampling instead needs $N\in\mathcal O\big((n+\log(1/\delta))/\varepsilon^2\big)$ samples for accuracy $\varepsilon$, a cost that grows as $\varepsilon$ shrinks.
In this sense, the value of training lies in the model rather than in the data.
Individual moments can be estimated efficiently on a classical computer. 

It remains unclear whether a classical algorithm can efficiently construct a single sampler that matches all these moments, and whether access to a dataset helps when the required accuracy on the moments exceeds what empirical resampling from the same data achieves. However, we note that if an efficient classical algorithm can construct a sampler matching all parity moments of every IQP circuit with arbitrary parity-phase gates to any requested inverse-polynomial accuracy, given the circuit description and a polynomial number of output samples whose count is independent of the requested accuracy, then such a sampler can also be constructed efficiently from the circuit description alone. We give the construction of the classical sampler supporting this claim in Appendix~\ref{app:dilute}.

In the following section, we therefore study the task of efficiently constructing a classical sampler that matches the parity moments of the trained circuit’s output distribution. We give the algorithm the circuit description and withhold the training dataset.

\subsection{Classical spoofing of benchmarks in deployment}
\label{sec:circuit-spoofing}
At deployment, a classical algorithm receives a description of the trained circuit but no samples from it and no training data, and must construct a classical sampler that reproduces the circuit's parity moments.
We first show that this is classically easy in the regime where total-variation hardness is conjectured, and then discuss why classical hardness cannot be ruled out in general.

\begin{definition}[Circuit-input moment matching problem]
\label{def:circuit-moment-spoofing}
Fix a family of polynomial-size quantum circuits $\mathcal C=\{\mathcal C_n\}_n$.
Given a description of $C_n\in\mathcal C_n$ and an accuracy $\varepsilon\in(0,1)$, the task is to output a description of a sampler with output distribution $D'_n$ satisfying one of the following guarantees:
\begin{enumerate}
    \item[(a)] \emph{Supplied-list.}
    The algorithm additionally receives a list $\mathcal S^n=(S_1,\ldots,S_m)$ with $m=\poly(n)$.
    The required guarantee is parity moment matching up to $\varepsilon$ (average or maximum, see \cref{def:moment-criterion}).
    
    \item[(b)] \emph{All-parities.}
    The required guarantee is parity moment matching up to $\varepsilon$ simultaneously over all parities.
\end{enumerate}
In either setting, the guarantee must hold with probability at least $2/3$ over the randomness of the algorithm.
We call a randomized classical algorithm which in $\poly(n,1/\varepsilon)$ time outputs description of efficient classical sampler an \emph{efficient classical spoofer}.
\end{definition}

The benchmark may reveal a polynomial list of parities in advance, or, e.g., if the benchmark is not known beforehand, one may require one sampler to match all parities simultaneously. Independently, one may require success for every circuit, or with high probability over a specified circuit ensemble. In either case the additive tolerance may be fixed or inverse polynomial in $n$. Average error over the parities of a supplied list, as in \cref{def:moment-criterion}(a), is a separate choice from averaging over circuits. Many variants are possible.

An efficient classical spoofer for an arbitrary polynomial-size quantum circuit family would imply $\BQP=\BPP$, even when required to match only a single output-bit parity moment to a fixed additive error $\varepsilon<1/3$.
Indeed, this moment can encode the acceptance probability of a quantum decision circuit, whose decision can then be recovered from samples produced by the spoofer. This reduction does not establish hardness for the IQP and boson-sampling models considered here, whose individual parity moments admit efficient classical additive estimation.
Since the listed moments can be estimated classically, we discuss below a spoofing procedure which first computes their target values and then constructs a classical sampler matching those values.

\paragraph{When spoofing is classically easy.}
Consider first a related task: instead of the circuit, we are given target values for corresponding parity moments; construct a classical sampler whose output distribution approximately reproduces them. This leads to the following values-input formulation.

\begin{definition}[Values-input moment matching problem]
\label{def:values-input-moment-matching}
Given the list of parities $\mathcal S^n=(S_1,\ldots,S_m)$, corresponding target values
$(a_1,\ldots,a_m)\in[-1,1]^m$ with $m=\poly(n)$ and an accuracy $\varepsilon\in(0,1)$, the task is to output a description of a sampler with output distribution $D'_n$ satisfying parity moment matching guarantee up to $\varepsilon$ (average or maximum, see \cref{def:moment-criterion}) with probability
at least $2/3$ over its internal randomness.
We call a classical algorithm solving this task efficient if both its runtime and the runtime of the output sampler are $\poly(n,1/\varepsilon)$.
\end{definition}

Consider the procedure that solves the values-input moment matching problem under the following promise: the supplied moment values must be close to those of some distribution whose entropy is at most $\xi$ below that of the uniform distribution.
The runtime of such a procedure is controlled by parameter $\xi$ and given as follows.
\begin{lemma}[Values-input solving under an entropy promise]
\label{lem:entropy-reconstruction}
Let $\mathcal U_n$ be uniform on $\{0,1\}^n$.
Given $\varepsilon\in(0,1)$, $\xi > 0$,
and a list
$\{(S_j,a_j)\}_{j=1}^{m}$ with
$S_j\subseteq[n]$ and $a_j\in[-1,1]$,
suppose that some distribution $D_n^\star$
satisfies
\[
    \max_{j\in[m]}
    |\mu_{D_n^\star}(S_j)-a_j|
    \leq\frac{\varepsilon}{4},
    \qquad
    D_{\mathrm{KL}}
    (D_n^\star\|\mathcal U_n)\leq\xi.
\]
There exists a randomized classical algorithm that, with probability at least $2/3$, outputs a classical sampler for a distribution $D'_n$ satisfying $\max_{j\in[m]} |\mu_{D'_n}(S_j)-a_j|\leq\varepsilon$.
The construction time and the time per generated sample are bounded by $\poly(n,m,\xi,\varepsilon^{-1})\exp\!\bigl(O(\xi/\varepsilon)\bigr)$.
This result establishes a sufficient condition that guarantees an efficient classical algorithm:
$\xi\leq c\varepsilon\log n$ for a fixed
constant $c$.
\end{lemma}

The proof is given in Appendix~\ref{app:mm-hardness}. The statement is about numerical targets only.
However, it applies to a circuit $C_n$ whenever (i) the listed moments of $D_{C_n}$ can be estimated classically, and (ii) $D_{C_n}$ is close to uniform in relative entropy. 
For the IQP and boson-sampling Born machines considered here, (i) holds to inverse-polynomial additive accuracy. A sufficient condition for (ii) is the following bound related to anticoncentration:
\begin{equation}
\label{eq:spoofing-collision-promise}
    \sum_{x\in\mathcal X_n}D_{C_n}(x)^2
    \leq\frac{n^\kappa}{|\mathcal X_n|},
\end{equation}
where $\kappa\ge 0$ is a fixed constant and $\mathcal X_n$ is the output space. Under this condition it implies $D_{\mathrm{KL}}(D_{C_n}\|U_{X_n})\le\kappa\log n$, which gives the following result.

\begin{theorem}[Circuit-input spoofing under anticoncentration]
\label{thm:collision-spoofing}
Fix constants $\kappa\geq0$ and $\varepsilon\in(0,1)$.
Let $C_n$ be a polynomial-size IQP circuit (or a boson-sampling interferometer), with output space $\mathcal X_n$.
Suppose that the condition given by \cref{eq:spoofing-collision-promise} is satisfied.
Given $C_n$ and any supplied list $\mathcal S^n=(S_1,\ldots,S_m)$ with $m=\poly(n)$, a randomized classical
algorithm outputs, with probability at least $2/3$, a classical sampler for a distribution $D'_n$ satisfying $\Delta_{\mathcal S^n}^{\max}(D_{C_n},D'_n)\leq\varepsilon$.
The construction time and the time per generated sample are bounded by $\poly(n)$.
\end{theorem}

The proof is given in the Appendix \ref{app:mm-hardness}.
The total variation sampling hardness results rely on the anticoncentration property.
Thus the typical instances on which total variation sampling is conjectured classically hard are classically spoofable under supplied-list parity moment matching.
The theorem also implies average supplied-list moment matching, since the average discrepancy is bounded by the maximum discrepancy.
For fixed $\kappa$ and $\varepsilon$, both construction and sampling take polynomial time.
However, the runtime bound does not establish polynomial dependence on $\varepsilon^{-1}$.
Nor does the theorem establish simultaneous all-parity matching: its construction depends on the supplied list, and applying it to all $2^n$ parities would require exponential time.
Thus, the entropy promise provides a regime in which efficient classical spoofing is provably possible.
Whether general circuit-input spoofing could be classically hard is the next question to discuss.

For IQP circuits, there is also a simple supplied-list case that works for every circuit at inverse-polynomial accuracy. Suppose the listed parity moment-specifying vectors (i.e., bitstrings specifying which marginals are considered) are linearly independent over $\mathbb F_2$, and let $M$ have these parity moment-specifying vectors as rows. Estimate each target moment $a_j$ to additive error $\varepsilon$ simultaneously with high probability, and clip the estimates $\widetilde a_j$ to $[-1,1]$. Draw independent bits $Y_j$ with $\Pr(Y_j=0)=(1+\widetilde a_j)/2$, and output $X=RY$ for a binary right inverse $R$ of $M$. Since $MX=Y$, each listed parity has the prescribed estimated mean. This gives maximum error at most $\varepsilon$ without an entropy promise.

\paragraph{Can spoofing be classically hard?}
Consider first the computational complexity of the values-input moment-matching problem of~\cref{def:values-input-moment-matching}. In Appendix C.2, we establish hardness in two regimes: average moment matching under an approximate-realizability promise, and maximum moment matching under an exact-realizability promise. In both cases, even at constant accuracy, an efficient classical reconstruction algorithm would imply $\NP\subseteq\BPP$, while allowing both construction and sampling to use quantum polynomial time would imply $\NP\subseteq \BQP$.
These results, however, concern general numerical target lists and do not establish
hardness of circuit-input spoofing, where target values $\{a_j\}_j$ are promised to be the moments of some quantum sampler.

We now return to moment-matching spoofing in the circuit-input setting: given a description of the target quantum circuit and a list of moments to match, the goal is to construct a classical sampler whose output distribution reproduces the specified moments of the target distribution. The task can be formally defined as a relational problem:
\begin{equation}
\label{eq:circuit-spoofing-relation}
    R
    :=
    \left\{
        \left(
            (C_n,\mathcal S^n,\varepsilon),
            G_n
        \right)
        :
        \Delta_{\mathcal S^n}^{\mathrm{max}}
        (D_{C_n},D_{G_n})
        \leq\varepsilon
    \right\},
\end{equation}
where $C_n\in\mathcal C_n$, $\mathcal S^n=(S_1,\ldots,S_m)$ with $m=\poly(n)$, $\varepsilon\in(0,1)$, and $G_n$ is a classical sampling circuit.
A natural approach has two steps: (a) estimate the listed moments from $C_n$, and (b) construct a classical sampler matching those estimates.
Having the circuit description as part of the input changes things at the complexity theory level.

First, a quantum polynomial-time algorithm can construct a suitable classical sampler.
Indeed, we can simply execute $C_n$ independently $N=\mathcal O(\varepsilon^{-2}\log(2m))$ times and output a classical circuit that uniformly resamples the stored outcomes.
By the concentration argument underlying \cref{lem:empirical-moment-matching}, the empirical distribution matches every listed moment to accuracy $\varepsilon$ with probability at least $2/3$.
Thus, at this accuracy, the relational problem $R$ lies in $\FBQP$.
For every input $(C_n,\mathcal S^n,\varepsilon)$, an efficient classical sampler $G_n$ satisfying the moment-matching requirement exists.
The possible computational difficulty lies entirely in finding such a sampler from the given input.

Now consider the following question: given input $(C_n,\mathcal S^n,\varepsilon)$ and a proposed sampler $G_n$, can a deterministic polynomial-time algorithm check whether $D_{G_n}$ matches the listed moments of $D_{C_n}$ to accuracy $\varepsilon$?
We establish such a verification procedure for a particular IQP family, with samplers specified by explicit weighted tables.
Suppose that $C_n=H^{\otimes n}D_FH^{\otimes n}$, where $D_F|z\rangle=(-1)^{F(z)}|z\rangle$ and $F$ is a Boolean polynomial of degree at most three.
We restrict the proposed sampler $G_n$ to have the following distribution: $D_{G_n}(x)=\sum_{i=1}^{m+1}w_i\delta_{x_i}(x)$, i.e., the sampler outputs $x_i\in\{0,1\}^n$ with probability $w_i$, which sum to one, with polynomially bounded description length.
Such sampler can be specified as a list $\{(x_i,w_i)\}_{i=1}^{m+1}$.
By Carathéodory's theorem, we have that for any IQP circuit as above, there always exists $\{(x_i,w_i)\}_{i=1}^{m+1}$, specifying a classical sampler $G_n$, such that $\Delta_{\mathcal S^n}^{\mathrm{max}}(D_{C_n},D_{G_n}) = 0$.
For such a classical sampler, we can compute the parity moments exactly and efficiently
\begin{equation}
    \mu_{D_{G_n}}(S_j) = \sum_{i=1}^{m+1}w_i\chi_{S_j}(x_i)
\end{equation}
For the cubic Boolean-phase IQP family,
the circuit's moments can also be computed
exactly in polynomial time: $ \mu_{D_{C_n}}(S)= 2^{-n}\sum_{x\in\{0,1\}^n}(-1)^{F(x)+F(x\oplus\mathbf1_S)}$.The exponent is a Boolean polynomial of degree at most two, whose exponential sum can be evaluated by classical linear algebra.
The verifier therefore computes both sets of listed moments exactly and checks whether their maximum (or average) discrepancy is at most $\varepsilon$.
Consequently, this problem formulation has a polynomial-size solution for every input, and we can check proposed solutions deterministically in polynomial time.
Its search task therefore belongs to $\TFNP$.

Thus, we conclude that cubic Boolean-phase IQP circuits and positive inverse-polynomial accuracy formulation of supplied-list spoofing therefore
\begin{equation}\label{eq: R star}
    R^\star \in \TFNP\cap\FBQP
\end{equation}
By~\cite{megiddo1991total}, a $\TFNP$ problem cannot be $\FNP$-complete unless $\NP=\coNP$, so the general reconstruction-hardness argument does not directly transfer to this circuit-input formulation.
This is unsurprising, \cref{eq: R star} places the task in $\FBQP$: a classical polynomial-time reduction from an $\mathsf{NP}$-complete problem to it would imply $\NP\subseteq\BQP$, contrary to the standard conjecture~\cite{aaronson2016space}. Nevertheless, membership in $\mathsf{TFNP}\cap\mathsf{FBQP}$ is compatible with classical hardness: the discrete logarithm problem lies in the same intersection and is widely believed, though not proven, to be classically hard. This alone is no evidence that our spoofing task is hard.
The discrete logarithm problem, however, is the core of a construction showing that, in general, it is possible to have models with accessible parity moments, while spoofing all moments is very likely intractable.
\begin{remark}[A non-spoofable model with tractable moments beyond IQP]
    We can provide a family of samplers which have the property that moments are tractable yet spoofing them to any constant precision given the description (but not samples!) from the model is likely intractable. The construction is contrived, and encodes discrete logarithm solving in the distribution while keeping moments easy to compute. 
    Under classical discrete-log hardness, the separation is between evaluating any requested parity moment and sampling from one law that matches all of them to constant error.
    We give the construction and the proof in Appendix~\ref{app:dlog}.
\end{remark}

The remark shows that, under classical hardness of the discrete logarithm, tractable moments do not make spoofing easy in general.
This model is likely not saying too much about spoofing IQP in particular.
We note that this family is immediately spoofed if even a single sample point from the distribution is given. Nonetheless, it is informative in showing there is no fundamental reason why tractable parity-moments would prohibit a quantum advantage. We also note that it is possible to combine this model with IQP-type models to have expressivity, hardness in certain points, and also tractable parity moments. 

Closer to IQP, for example, there exists a generalization which allows for a hardness
reduction from the so-called white-box Simon's problem, whose classical
intractability remains a standing assumption~\cite{ilango2025cryptography}.
In particular, consider an IQP model in which
the diagonal operator acts as
\begin{equation}
    D_g|x\rangle =
    \exp\left(-i\frac{2\pi}{2^n}g(x)\right)|x\rangle,
\end{equation}
where $g:\{0,1\}^n\rightarrow\{0,1\}^n$ is an arbitrary
efficiently computable classical function, whose outputs are
interpreted as integers. Such operators can be efficiently
implemented using reversible computation and phase kickback,
and the model contains standard IQP as a special case, up to
discretization of the rotation angles. Importantly, individual
parity moments of this generalized model remain efficiently
estimable to inverse-polynomial additive precision.
However, efficient classical spoofing of all parity moments
simultaneously to inverse-polynomial additive precision in
this model would imply an efficient classical algorithm for
the so-called white-box Simon's problem, whose worst-case
classical hardness is an assumption explicitly considered
in recent work in cryptography~\cite{ilango2025cryptography}. We give the construction which support this in Appendix~\ref{app: simon}.

We note that the particular instances of generalized IQP
used in our reduction involve only two phases, $0$ and $\pi$,
whereas standard IQP allows arbitrary rotation angles.
Conversely, standard IQP requires the phase function to admit
a sparse Fourier representation modulo $2\pi$.
Thus, hardness of white-box Simon's problem does not directly
imply hardness of spoofing standard IQP, nor would efficient
spoofing of standard IQP imply efficient spoofing of the
generalized model. Likewise, an efficient classical solution
to white-box Simon's problem would not in itself establish
efficient spoofing of either model in the worst case.
Finally, our reduction does not directly extend to constant
additive error, as recovering the hidden period from the
spoofer's samples then encompasses the learning parity with
noise problem.

For IQP-QCBMs themselves, however, it remains open whether, given only the circuit description, a polynomial-time classical algorithm can construct, for every circuit, one efficient sampler matching all its parity moments simultaneously to inverse-polynomial additive error.

We highlight however that, in our view, even the existence of a perfect spoofer does not negate the possible utility and advantage of the quantum models, as the valuable aspects of the target distribution may lie beyond moments. This follows from the facts that the empirical data distributions already satisfy the condition to good error for big datasets, and for more general arguments see \cite{dunjko2026note}.
In contrast, achieving the target distribution to total variation distance in all cases would leave very little room for any utility.

\section{Discussion}
\label{sec:conclusion}

In this paper we studied when a quantum computer provably helps in a generative modeling task, distinguishing two sources of classical hardness: identifying the right generator from
data, and generating new samples from it. For generation, a single sequence of hard distributions suffices for a separation
based on generation if it admits efficient quantum sampling and
is hard to sample approximately with polynomial-size classical
circuits. We construct three such sequences based on
$\mathsf{BQP}$ decision problems, IQP sampling, and boson sampling. For identification, which we study in the proper setting, we
gave the simplest constructions showing that such separations exist for
genuinely quantum distributional concept classes.

In the TCDQ paradigm, both learning separations and classical spoofing at
deployment depend on the criterion used to judge the generated samples.
 When the benchmark is total variation, TCDQ models can exhibit learning separations: special version of BSBMs and
IQP-QCBMs can be trained classically while containing classically hard
distributions. However, the parity moment matching is weaker than total variation. For any inverse-polynomial tolerance, direct resampling from a
sufficiently large polynomial-size dataset suffices to match all
target parity moments with high probability. However, a quantum model may still be beneficial if its inductive bias helps to capture
feature of the target distribution beyond what approximate
parity moment matching can certify.

Given only the description of the trained circuit, a classical
algorithm can efficiently construct a sampler that matches any
supplied polynomial-size list of parity moments in the
anticoncentrated regime. For IQP circuits, efficient matching is
also possible whenever the supplied parity masks are linearly
independent. For a particular family of IQP circuits, the spoofing
problem lies in $\mathsf{TFNP}\cap\mathsf{FBQP}$, which includes
factoring, a problem believed to be classically hard. Finally, we also give
TCDQ constructions for which efficient classical moment spoofing
would imply efficient classical algorithms for discrete logarithm or for
the white-box Simon problem, respectively.

\section*{Acknowledgments}
This work is part of the Divide \& Quantum project
(project no.~1389.20.241) within the NWA-ORC programme,
funded in part by the Dutch Research Council (NWO).
A.K.\ and V.D.\ acknowledge support from the Dutch National
Growth Fund (NGF) through the Quantum Delta NL programme.
V.D.\ also acknowledges support from the Dutch Research Council
(NWO/OCW) through the Quantum Software Consortium programme
(project no.~024.003.037). This work was co-funded by the
European Union under Horizon Europe through the ERC Consolidator
Grant BeMAIQuantum (grant agreement no.~101124342).

\printbibliography

\appendix

\section{Proofs for hard-to-generate families}
\subsection{Family from IQP sampling}\label{app:iqp}
The proof of the generation hardness for the family from IQP sampling has two steps. First,~\cref{lem:cond-sampler} turns a classical generator for a joint distribution into a sampler for a supplied input, which is accurate on average over inputs. 
Then,~\cref{lem:iqp-avg} shows that such an average-case sampler for IQP circuits already suffices for the argument of~\cite{bremner2016average}.

\begin{lemma}[Sampling for a supplied circuit, given joint sampler]
\label{lem:cond-sampler}
Let $J(x,y)=\mu(x)D_x(y)$ be a distribution over pairs of bitstrings, and let $C$ be a classical circuit (acting on uniformly random bits $r$) whose output distribution satisfies $\lVert J-D_C\rVert_{\mathrm{TV}}\le\eta$.
There is a randomized algorithm with an $\NP$ oracle that, given $C$, $x$, and a failure-probability parameter $\gamma\in(0,1)$, runs in time $\poly(|C|,\log(1/\gamma))$and outputs $y\sim \tilde D_x$ such that
\begin{equation}
\mathbb{E}_{x\sim\mu}\lVert\tilde D_x-D_x\rVert_{\mathrm{TV}}\le2\eta+\gamma.
\end{equation}
\end{lemma}

\begin{proof}
Let $\nu$ be the distribution of the first output of $C$, and $Q_x$ the distribution of its second output conditioned on the first being $x$ (a fixed default distribution if $\nu(x)=0$), so that $D_C(x,y)=\nu(x)Q_x(y)$.
Replacing $\nu$ by $\mu$ gives $R(x,y)=\mu(x)Q_x(y)$, with $\lVert D_C-R\rVert_{\mathrm{TV}}=\lVert\nu-\mu\rVert_{\mathrm{TV}}\le\eta$, since forgetting the second output cannot increase the total variation
distance. 
Hence
\begin{equation}
\mathbb{E}_{x\sim\mu}\lVert D_x-Q_x\rVert_{\mathrm{TV}}
=\lVert J-R\rVert_{\mathrm{TV}}
\le\lVert J-D_C\rVert_{\mathrm{TV}}+\lVert D_C-R\rVert_{\mathrm{TV}}
\le2\eta.
\end{equation}
It remains to sample from $Q_x$.
If $r$ is drawn uniformly from $W_x=\{r:\text{the first output of }C(r)\text{ is }x\}$, then the second output
of $C(r)$ has distribution exactly $Q_x$. 
Membership in $W_x$ can be checked in polynomial time given $C$, so whether $W_x$ is empty can be decided with one
$\NP$ query. 
If $W_x$ is empty, $Q_x$ is the default distribution, which we sample directly.
Otherwise, the algorithm of~\cite{bellare2000uniform} succeeds with constant probability, using an $\mathsf{NP}$ oracle, and on success returns a uniformly random element of $W_x$.
We run it $O(\log(1/\gamma))$ times independently, so that all runs fail with probability at most $\gamma$, and in
that case output a sample of the default distribution.
The output distribution $\tilde D_x$ thus differs from $Q_x$ only on an event of probability at most $\gamma$, so $\lVert\tilde D_x-Q_x\rVert_{\mathrm{TV}}\le\gamma$.
Combined with the previous bound via the triangle inequality, this gives the claim, and the total running time is $\mathrm{poly}(|C|,\log(1/\gamma))$
\end{proof}

\begin{lemma}[Average-case IQP sampling gives the ngap estimator]
\label{lem:iqp-avg}
Let $\mathcal{O}$ be a randomized algorithm that, given the description $b\in\{0,1\}^d$ of an IQP circuit, outputs $s\in\{0,1\}^n$ with a distribution $\tilde D_b$ that approximates the circuit's output distribution $D_b$ on
average, i.e.\ $\mathbb{E}_b\lVert\tilde D_b-D_b\rVert_{\mathrm{TV}}\le1/384$ for uniformly random $b$. Write $\mathcal{O}(b,r)$ for its output on coins $r$.
Then a randomized polynomial-time classical algorithm with an $\mathsf{NP}^{\mathcal{O}}$ oracle approximates $\mathrm{ngap}(f)^2$ to relative error $1/4+o(1)$, with probability at least $2/3$, for at least a $1/24$ fraction of uniformly random cubic polynomials $f=h_b+s\cdot x$, i.e.\ with $b\in\{0,1\}^d$ and $s\in\{0,1\}^n$ uniformly random.
\end{lemma}

\begin{proof}
As we noted in the main text, $\mathrm{ngap}(f)^2=D_b(s)$. So we must estimate the probability that the IQP circuit $b$ outputs $s$, for uniformly random $(b,s)$.
The idea is that the sampler's own probability $\tilde D_b(s)$ is a good estimate of $D_b(s)$ for many pairs, and that it can be computed by counting the random strings of $\mathcal{O}$ that lead to $s$.

\emph{Step 1: the error is small on average.} For fixed $b$, averaging over the uniformly random $s$ gives
\begin{equation}
\mathbb{E}_s\big|\tilde D_b(s)-D_b(s)\big|
=2^{-n}\sum_{s}\big|\tilde D_b(s)-D_b(s)\big|
=2^{1-n}\,\lVert\tilde D_b-D_b\rVert_{\mathrm{TV}}.
\end{equation}
Averaging over $b$ and using the assumption on $\mathcal{O}$ we have,
\begin{equation}
\label{eq:avg-err}
\mathbb{E}_{b,s}\big|\tilde D_b(s)-D_b(s)\big|
\le2^{1-n}\cdot\frac{1}{384}=\frac{2^{-n}}{192}.
\end{equation}

\emph{Step 2: on many pairs, the error is small compared to $D_b(s)$.}
We call a pair $(b,s)$ good if
\begin{equation}
\text{(i)}\ \ \big|\tilde D_b(s)-D_b(s)\big|\le\frac{2^{-n}}{8}
\qquad\text{and}\qquad
\text{(ii)}\ \ D_b(s)\ge\frac{2^{-n}}{2},
\end{equation}
and show that at least a $1/24$ fraction of pairs is good. By Markov's inequality and~\eqref{eq:avg-err}, condition (i) fails for at most a fraction $\frac{2^{-n}/192}{2^{-n}/8}=\frac{1}{24}$ of pairs.
Condition (ii) holds for at least a $1/12$ fraction of pairs, since the output probabilities of random IQP circuits anticoncentrate.
Indeed, $\mathbb{E}_{b,s}D_b(s)=2^{-n}$, because each $D_b$ is a distribution on $2^n$ outcomes, and $\mathbb{E}_{b,s}D_b(s)^2\le3\cdot2^{-2n}$~\cite{bremner2016average}, so the Paley-Zygmund inequality gives
\begin{equation}
\Pr_{b,s}\Big[D_b(s)\ge\tfrac12\,2^{-n}\Big]
\ge\Big(1-\tfrac12\Big)^2\frac{\big(\mathbb{E}_{b,s}D_b(s)\big)^2}{\mathbb{E}_{b,s}D_b(s)^2}
\ge\frac{1}{12}.
\end{equation}
Hence both conditions hold for at least a $1/12-1/24=1/24$ fraction of pairs.
On a good pair, (i) and (ii) give
$|\tilde D_b(s)-D_b(s)|\le\frac14\cdot\frac{2^{-n}}{2}\le\frac14D_b(s)$, i.e.
\begin{equation}
\label{eq:good}
\tfrac34\,D_b(s)\le\tilde D_b(s)\le\tfrac54\,D_b(s),
\end{equation}
so $\tilde D_b(s)$ approximates $D_b(s)$ to relative error $1/4$.

\emph{Step 3: computing the estimate.} Let $\ell=\mathrm{poly}(n)$ be the number of coins used by $\mathcal{O}$.
Then
\begin{equation}
\tilde D_b(s)=\Pr_{r\in\{0,1\}^\ell}\big[\mathcal{O}(b,r)=s\big]
=\frac{\big|\{r:\mathcal{O}(b,r)=s\}\big|}{2^\ell}
\end{equation}
is the fraction of coin strings for which $\mathcal{O}$ outputs $s$. 
Stockmeyer's approximate counting (see e.g. Theorem~26 of~\cite{aaronson2011computational}) estimates such fractions to
within a multiplicative factor $1+1/n$: given $b$ and $s$, a randomized polynomial-time algorithm with an $\mathsf{NP}^{\mathcal{O}}$ oracle outputs $\hat R$ with $|\hat R-\tilde D_b(s)|\le\tilde D_b(s)/n$, with probability at least $2/3$.
Our algorithm reads off $b$ and $s$ from $f$, runs this procedure, and outputs $\hat R$. On a good pair, with probability at least $2/3$,
\begin{equation}
\big|\hat R-D_b(s)\big|
\le\big|\hat R-\tilde D_b(s)\big|+\big|\tilde D_b(s)-D_b(s)\big|
\le\frac{\tilde D_b(s)}{n}+\frac{D_b(s)}{4}
\le\Big(\frac14+\frac{5}{4n}\Big)D_b(s),
\end{equation}
where the last step uses $\tilde D_b(s)\le\frac54D_b(s)$ from~\eqref{eq:good}.
Since $5/(4n)=o(1)$ and good pairs form at least a $1/24$ fraction, this proves the lemma.
\end{proof}

\begin{theorem}[IQP: generation hardness]
If $\{J^{\mathrm{IQP}}_n\}_n$ is efficiently classically approximately generable to accuracy $1/2000$, then a randomized algorithm with an $\NP^{\NP}$ oracle and polynomial advice approximates $\mathrm{ngap}(f)^2$ to relative error $1/4+o(1)$ for at least a $1/24$ fraction of uniformly random cubic polynomials $f$.
If, in addition, Conjecture~3 of~\cite{bremner2016average} holds, then the polynomial hierarchy collapses to its fourth level.
\end{theorem}

\begin{proof}
Let $\{C_n\}_n$ be polynomial-size classical circuits that generate $\{J^{\mathrm{IQP}}_n\}_n$ to accuracy $\eta=1/2000$.
By~\cref{lem:cond-sampler} with $\mu$ uniform on $\{0,1\}^d$ and $\gamma=1/2000$, there is a randomized polynomial-time algorithm $\mathcal{O}$ with an $\mathsf{NP}$ oracle and $C_n$ as advice, given $b$, samples from a distribution $\tilde D_b$ with $\mathbb{E}_b\lVert\tilde D_b-D_b\rVert_{\mathrm{TV}}\le2\eta+\gamma=3/2000<1/384$.
We write its output as $\mathcal{O}(b,r)$, so that $\tilde D_b(s)$ is the fraction of strings $r$ with $\mathcal{O}(b,r)=s$. 
For each fixed $r$ the computation is deterministic, so $\mathcal{O}\in\mathsf{FP}^{\mathsf{NP}}/\mathsf{poly}$. 

By~\cref{lem:iqp-avg}, an estimator in $\mathsf{FBPP}^{\mathsf{NP}^{\mathcal{O}}}$ approximates $D_b(s)=\mathrm{ngap}(h_b+s\cdot x)^2$ to relative error $1/4+o(1)$ for at least a $1/24$ fraction of pairs $(b,s)$.
Since $\mathcal{O}\in\mathsf{FP}^{\mathsf{NP}}/\mathsf{poly}$, its $\mathsf{NP}^{\mathcal{O}}$ oracle can be replaced by an $\mathsf{NP}^{\mathsf{NP}}$ oracle: an $\mathsf{NP}$ machine can run $\mathcal{O}$ itself and send the $\mathsf{NP}$ queries of $\mathcal{O}$ to its own $\mathsf{NP}$ oracle, provided the estimator includes $C_n$ in each
query.
Hence the estimator lies in $\mathsf{FBPP}^{\mathsf{NP}^{\mathsf{NP}}}/\mathsf{poly}$, which is the first claim.

Call the pairs $(b,s)$ covered by~\cref{lem:iqp-avg} good. Repeating the estimator $O(d+n)$ times and taking the median
makes its failure probability on each good pair smaller than $2^{-(d+n)}$.
There are at most $2^{d+n}$ pairs, so one string of coins succeeds on all good pairs at once. Adding this string to the advice gives a deterministic estimator in $\mathsf{FP}^{\mathsf{NP}^{\mathsf{NP}}}/\mathsf{poly}
=\mathsf{FP}^{\Sigma_2^{\mathsf{p}}}/\mathsf{poly}$.
Conjecture~3 of~\cite{bremner2016average} states that this approximation task is $\#\mathsf{P}$-hard: for any oracle $A$ that solves it, $\mathsf{P}^{\#\mathsf{P}}\subseteq\mathsf{BPP}^{A}$.
Hence $\mathsf{P}^{\#\mathsf{P}}\subseteq\mathsf{BPP}^{\Sigma_2^{\mathsf{p}}}/\mathsf{poly}$.
Using randomization argument we have $\mathsf{BPP}^{\Sigma_2^{\mathsf{p}}}/\mathsf{poly}
=\mathsf{P}^{\Sigma_2^{\mathsf{p}}}/\mathsf{poly}$, so $\mathsf{P}^{\#\mathsf{P}}\subseteq\mathsf{P}^{\Sigma_2^{\mathsf{p}}}/\mathsf{poly}$.
By Toda's theorem, $\mathsf{PH}\subseteq\mathsf{P}^{\#\mathsf{P}}$, so in particular $\Sigma_3^{\mathsf{p}}\subseteq\mathsf{P}^{\Sigma_2^{\mathsf{p}}}/\mathsf{poly}$.
The Karp--Lipton theorem states that $\mathsf{NP}\subseteq\mathsf{P}/\mathsf{poly}$ implies $\Sigma_2^{\mathsf{p}}=\Pi_2^{\mathsf{p}}$, and it holds relative to any oracle.
Relative to a $\Sigma_2^{\mathsf{p}}$, $\mathsf{NP}$ becomes $\Sigma_3^{\mathsf{p}}$, $\mathsf{P}/\mathsf{poly}$ becomes $\mathsf{P}^{\Sigma_2^{\mathsf{p}}}/\mathsf{poly}$, and $\Sigma_2^{\mathsf{p}}=\Pi_2^{\mathsf{p}}$ becomes
$\Sigma_4^{\mathsf{p}}=\Pi_4^{\mathsf{p}}$.
The inclusion above is exactly the hypothesis, so $\Sigma_4^{\mathsf{p}}=\Pi_4^{\mathsf{p}}$, i.e. the polynomial hierarchy collapses to its fourth level.
\end{proof}

\subsection{Family from boson sampling}\label{app:bs}
\paragraph{The family.}
Fix $n,t\ge1$. A sample of $J^{\mathrm{BS}}_{n,t}$ must be a finite bitstring, so it cannot contain an exact Haar-random isometry $A$.
Instead, it contains the label $a(A)$, obtained by keeping $b$ bits of precision of the real and imaginary parts of each entry of $A$, and the quantum generator implements the isometry $V(a)=a(a^\dagger a)^{-1/2}$ closest to $a=a(A)$. The only property of this construction that we use is that, for $b$ large enough,the implemented experiment is close to the ideal one: for every $A$, with $a=a(A)$ we have
\begin{equation}\label{eq:bs-rounding}
\lVert p_{V(a)}-p_A\rVert_{\mathrm{TV}}\leq 2n\,2^{-b}\sqrt{2mn}\le\frac{1}{100t},
\end{equation}
We take $m=\mathrm{poly}(n,t)$ modes, with the precise choice of $m(n,t)$ deferred to the proof of main theorem.  Hence \eqref{eq:bs-rounding} holds with $b=\lceil\log_2(400\,nt\sqrt{2mn})\rceil=O(\log(nt))$ bits.

The following lemma is the boson-sampling counterpart of \cref{lem:iqp-avg} for IQP sampling provided above.
\begin{lemma}[Average boson sampler gives a $|\mathrm{GPE}|^2_\pm$ solver]
\label{lem:bs-gpe}
Let $\varepsilon,\delta\in(0,1)$ and $m\ge Kn^5\delta^{-1}\log^2(2n/\delta)$ for a sufficiently large constant $K$.
Let $\mathcal{O}$ be a randomized algorithm that, given an $m\times n$ isometry $A$ specifying a boson sampling interferometer, outputs samples from the probability distribution $q_A$.
Suppose that $\mathcal{O}$ approximates boson sampling on average over Haar-random interferometers:
\begin{equation}
\label{eq:bs-avg}
\mathbb{E}_{A} \lVert q_A-p_A\rVert_{\mathrm{TV}}\le\varepsilon\delta/24 ,
\end{equation}
where $A$ is Haar-random and $p_A$ is the ideal distribution defined by~\cref{eq:bs distribution}.
Then a randomized polynomial-time algorithm with an $\mathsf{NP}^{\mathcal{O}}$ oracle solves $|\mathrm{GPE}|^2_\pm$ at accuracy $\varepsilon$ and confidence $\delta$: given an $n\times n$ matrix $X$ of i.i.d.\ standard complex
Gaussians, it outputs $Z$ with $\bigl|Z-|\mathrm{Per}(X)|^2\bigr|\le\varepsilon\,n!$, with probability at least $1-\delta$ over $X$ and its coins.
\end{lemma}

\begin{proof}
We split the proof into four steps.

\emph{Step 1: hiding $X$.} The idea is to hide $X$ inside a Haar-random interferometer and to read off $|\mathrm{Per}(X)|^2$ from one output probability. By hiding lemma of~\cite{aaronson2011computational}, a randomized polynomial-time
procedure turns $X$ into an isometry $A$ and a collision-free outcome $T$, with
\begin{equation}
p_A(T)=\frac{|\mathrm{Per}(X)|^2}{m^n},
\end{equation}
such that, except with probability $\delta/4$, $A$ is Haar-random and $T$ is uniform among the $N=\binom{m}{n}$ collision-free outcomes, independently of $A$. In Steps~2 and~3 we assume that hiding succeeded.

\emph{Step 2: the error is small on average.}
Let $\beta:=\varepsilon\delta/24$. 
For fixed $A$, averaging over the uniform $T$ gives $\frac1N\sum_T|q_A(T)-p_A(T)|\le\frac2N\lVert q_A-p_A\rVert_{\mathrm{TV}}$ and $\frac1N\sum_T q_A(T)\le\frac1N$, where the sums run over the collision-free
outcomes.
Averaging over $A$ then gives
\begin{equation}
\label{eq:bs-twobounds}
\mathbb{E}_{A,T}\,|q_A(T)-p_A(T)|\le\frac{2\beta}{N},\qquad
\mathbb{E}_{A,T}\,q_A(T)\le\frac1N .
\end{equation}

\emph{Step 3: estimating $q_A(T)$.} Let $\ell$ be the number of coins used by $\mathcal{O}$.
Then
\begin{equation}
q_A(T)=\Pr_{\rho\in\{0,1\}^\ell}\bigl[\mathcal{O}(A,\rho)=T\bigr]
=\frac{\bigl|\{\rho:\mathcal{O}(A,\rho)=T\}\bigr|}{2^\ell}
\end{equation}
is the fraction of coin strings for which $\mathcal{O}$ outputs $T$.
Stockmeyer's approximate counting estimates such fractions: given $A$ and $T$, a randomized polynomial-time algorithm with an $\mathsf{NP}^{\mathcal{O}}$ oracle outputs $\hat q$ with
\begin{equation}
|\hat q-q_A(T)|\le\alpha\,q_A(T),\qquad\alpha=\frac{\varepsilon\delta}{16},
\end{equation}
except with probability $\delta/4$ over its coins. When this holds, the triangle inequality gives
\begin{equation}
R:=|\hat q-p_A(T)|\le|q_A(T)-p_A(T)|+\alpha\,q_A(T).
\end{equation}
Using~\cref{eq:bs-twobounds} we have that, $\mathbb{E}_{A,T}R\le(2\beta+\alpha)/N$, so by Markov's inequality
\begin{equation}
\Pr_{A,T}\Bigl[R>\frac{\varepsilon}{2N}\Bigr]
\le\frac{2(2\beta+\alpha)}{\varepsilon}
\le\frac{2}{\varepsilon}\Bigl(\frac{\varepsilon\delta}{12}+\frac{\varepsilon\delta}{16}\Bigr)
=\frac{7\delta}{24}.
\end{equation}

\emph{Step 4: the final output.} We output $Z=m^n\hat q$. Since $N\ge(m-n)^n/n!$ and $m\ge3n^2$,
\begin{equation}
\frac{m^n}{N}\le n!\Bigl(1-\frac nm\Bigr)^{-n}\le n!\,e^{2n^2/m}\le2\,n! .
\end{equation}
Unless hiding fails, counting fails, or $R>\varepsilon/(2N)$, we therefore have
\begin{equation}
\bigl|Z-|\mathrm{Per}(X)|^2\bigr|=m^n\,|\hat q-p_A(T)|
\le\frac{m^n}{N}\cdot\frac{\varepsilon}{2}\le\varepsilon\,n! .
\end{equation}
By a union bound, the failure probability is at most
$\delta/4+\delta/4+7\delta/24<\delta$.
\end{proof}

\begin{theorem}[BS: generation hardness]
If classical circuits of size $\mathrm{poly}(n,t)$ generate $J^{\mathrm{BS}}_{n,t}$ to accuracy $1/t$ for all sufficiently large n and t, then $|\mathrm{GPE}|^2_\pm\in\mathsf{Heur}(\mathsf{FBPP}^{\mathsf{NP}^{\mathsf{NP}}})/\mathsf{poly}$.
If, in addition, the permanent-of-Gaussians and permanent anticoncentration conjectures~\cite{aaronson2011computational} hold, then the polynomial hierarchy collapses to its fourth level.
\end{theorem}

\begin{proof}
Let $\{C_{n,t}\}$ be classical circuits of size $\mathrm{poly}(n,t)$ that generate $J^{\mathrm{BS}}_{n,t}$ to accuracy $1/t$.
In $J^{\mathrm{BS}}_{n,t}$, the interferometer label is $a=a(A)$ for a Haar-random $A$. Given $a$, the output distribution of the boson sampler is $p_{V(a)}$.
Using~\cref{lem:cond-sampler} with $\eta=\gamma=1/t$, therefore gives a randomized polynomial-time algorithm with an $\mathsf{NP}$ oracle and $C_{n,t}$ as advice that, given a label $a$, output sample from a distribution $\tilde D_a$ with
\begin{equation}
\mathbb{E}_A\lVert\tilde D_a-p_{V(a)}\rVert_{\mathrm{TV}}\le\frac3t,  \qquad a=a(A).
\end{equation}
We define a randomized algorithm
$\mathcal{O}$ that, given an interferometer $A$, samples from the distribution $q_A:=\tilde D_{a(A)}$.
By the triangle inequality and~\cref{eq:bs-rounding},
\begin{equation}
\mathbb{E}_A\lVert q_A-p_A\rVert_{\mathrm{TV}}
\le\mathbb{E}_A\lVert\tilde D_a-p_{V(a)}\rVert_{\mathrm{TV}}
+\mathbb{E}_A\lVert p_{V(a)}-p_A\rVert_{\mathrm{TV}}
\le\frac3t+\frac{1}{100t}<\frac4t ,
\end{equation}
Given $\varepsilon$ and $\delta$, take $t=\lceil 200/(\varepsilon\delta)\rceil$.
Then $4/t\leq\varepsilon\delta/50<\varepsilon\delta/24$,and all the assumptions of~\cref{lem:bs-gpe} are satisfied.

Thus, it gives an estimator in $\mathsf{FBPP}^{\mathsf{NP}^{\mathcal{O}}}$ that solves $|\mathrm{GPE}|^2_\pm$
at accuracy $\varepsilon$ and confidence $1-\delta$. Since $\mathcal{O}$, with its randomness fixed, is computable in polynomial time with an $\mathsf{NP}$ oracle and $C_{n,t}$ as advice, the $\mathsf{NP}^{\mathcal{O}}$ oracle can be
replaced by an $\mathsf{NP}^{\mathsf{NP}}$ oracle with the same advice.
Hence
\[
|\mathrm{GPE}|^2_\pm\in\mathsf{Heur}\bigl(\mathsf{FBPP}^{\mathsf{NP}^{\mathsf{NP}}}\bigr)/\mathsf{poly}.
\]

Under the permanent anticoncentration and permanent-of-Gaussians conjectures, $\mathsf{P}^{\#\mathsf{P}}\subseteq\mathsf{BPP}^{\mathcal{E}}$ for any oracle
$\mathcal{E}$ that solves $|\mathrm{GPE}|^2_\pm$~\cite{aaronson2011computational}. 
We can fix the estimator's randomness as additional polynomial
advice for each choice of parameters, obtaining such an oracle.
Consequently,
\[
\mathsf{P}^{\#\mathsf{P}}\subseteq\mathsf{BPP}^{\Sigma_2^{\mathsf{p}}}/\mathsf{poly}
=\mathsf{P}^{\Sigma_2^{\mathsf{p}}}/\mathsf{poly},
\]
By Toda's theorem
\[
\Sigma_3^{\mathsf{p}}\subseteq\mathsf{PH}\subseteq\mathsf{P}^{\#\mathsf{P}}
\subseteq\mathsf{P}^{\Sigma_2^{\mathsf{p}}}/\mathsf{poly}.
\]
Applying the Karp--Lipton theorem relative to a $\Sigma_2^{\mathsf{p}}$-complete oracle yields $\Sigma_4^{\mathsf{p}}=\Pi_4^{\mathsf{p}}$, so the polynomial hierarchy collapses to its fourth level.
\end{proof}

\section{Proofs for identification separations}
\begin{lemma}[Improper classification collapse]
\label{lem:cq-qq}
In the improper gen-PAC setting, $\mathrm{CQ}=\mathrm{QQ}$.
\end{lemma}

\begin{proof}
We follow the same idea suggested in~\cite{gyurik2023exponential} for supervised learning.
The inclusion $\mathrm{CQ}\subseteq\mathrm{QQ}$ is immediate, since a quantum
learner can simulate a classical one and the generator class is unchanged.

Now let $\mathcal{D}\in\mathrm{QQ}$, and let $\mathcal{A}_Q$ be a quantum learner that shows this: it runs in time $\mathrm{poly}(n,1/\varepsilon,1/\delta)$ and outputs generators from a hypophyses class $\mathcal{G}$ whose elements run in quantum polynomial time.
For a dataset $T$ and parameters $\varepsilon,\delta>0$, define the generator
\begin{equation*}
G_{T,\varepsilon,\delta}:\quad\text{run }\mathcal{A}_Q(T,\varepsilon/2,\varepsilon\delta/2)
\text{ to obtain a specification }G\in\mathcal{G},\text{ then run }G\text{ and output its sample,}
\end{equation*}
and let $\mathcal{G}':=\{G_{T,\varepsilon,\delta}\}_{T,\varepsilon,\delta}$ be the class of all such generators.
Since all of them use the same $\mathcal{A}_Q$, each generator is specified by the string $(T,\varepsilon,\delta)$, of length $\mathrm{poly}(n,1/\varepsilon,1/\delta)$.
It runs in quantum polynomial time, since both $\mathcal{A}_Q$ and every $G\in\mathcal{G}$ do.
Let $\mathcal{A}_C$ be the classical algorithm which, on input $(T,\varepsilon,\delta)$, outputs the specification $(T,\varepsilon,\delta)$ of $G_{T,\varepsilon,\delta}$.
It performs no computation: just copying its input, so it is classical with runtime $\mathrm{poly}(n,1/\varepsilon,1/\delta)$.

It remains to show that $G_{T,\varepsilon,\delta}$ achieves the required accuracy.
Let \(D_n\in\mathcal D_n\) be an arbitrary target distribution, and fix a training dataset \(T\) drawn i.i.d. from \(D_n\).
Since each execution of $G_{T,\varepsilon,\delta}$ runs $\mathcal A_Q$ with fresh algorithm randomness, different $G_{T,\varepsilon,\delta}$ executions may use different generators $G=\mathcal A_Q(T,\varepsilon/2,\varepsilon\delta/2; r)$. 
Define failure probability of the quantum learner for a fixed $T$:
\begin{equation}
    q_T:=\Pr_r\left[\|D_G-D_n\|_{\mathrm{TV}}>\varepsilon/2\right]
\end{equation}
With probability \(1-q_T\), the returned generator has total variation error at most $\varepsilon/2$, and with probability \(q_T\), its error is at most \(1\). Thus, we have upper bound:
\begin{equation}
    \|D_{G_{T,\varepsilon,\delta}}-D_n\|_{\mathrm{TV}} \leq (1-q_T)\frac{\varepsilon}{2}+q_T \leq\frac{\varepsilon}{2}+q_T.
\end{equation}
By the PAC guarantee of \(A_Q\), the failure probability over both the training dataset and the internal randomness is at most \(\varepsilon\delta/2\), which gives $\mathbb E_T[q_T] = \Pr_{T,r}(\text{learner fails}) \leq\frac{\varepsilon\delta}{2}$.
Applying Markov's inequality gives $\Pr_T[q_T>\varepsilon/2]\leq\delta$.
Combining these inequalities, we get $\Pr_T\left[\|D_{G_{T,\varepsilon,\delta}}-D_n\|_{\mathrm{TV}}\leq\varepsilon
\right]\geq1-\delta$.
\end{proof}

\begin{theorem}[Identification learning separations]
    For distributional concept class, specified by~\cref{eq: BQP-hidden concept class} there exist efficient quantum identification algorithm as in~\cref{def:ident algo}, but there exist no efficient classical one, unless $(\mathcal{L}_P,U_{\mathcal{L}_P})\in {\HeurBPPsNP}^{\NP^{\NP}}$, where $\mathcal{L}_P\in\PromiseBQP$, $U_{\mathcal{L}_P}$ is uniform over the promise set. 
\end{theorem}
\begin{proof}
\emph{Efficient quantum identification.}
Let the dataset size be $N=\lceil n+\log_2(4/\delta)\rceil$.
Since $\mathcal{L}_P\in\PromiseBQP$, by amplification we can evaluate $f_n(x_\ell)$ on all samples of an admissible dataset correctly with probability at least
$1-\delta/4$.
Denote this event by $E:=\{\hat f_n(x_\ell)=f_n(x_\ell) \text{ for all }\ell\in[N]\}$ and the obtained estimates by $\hat f_n(x_\ell)$.
Set $b_\ell:=y_\ell\oplus\hat f_n(x_\ell)$ and solve the linear system
\[
    \alpha\cdot u_\ell=b_\ell,\qquad \ell\in[N],
\]
over $\mathbb F_2$ by Gaussian elimination.
If the system is feasible, output a uniformly random solution; otherwise, output any label satisfying the first equation, which exists since $u_1\neq 0^n$.
The algorithm runs in polynomial time.

Now we check that the conditions for the identification algorithm are satisfied. For Condition~1, a union bound gives
\[
\Pr[\operatorname{span}(u_1,\ldots,u_N)
\neq\mathbb F_2^n]
\leq (2^n-1)2^{-N}\leq\delta/4.
\]
Thus, by a union bound, with probability at least
$1-\delta/2$, both $E$ holds and the vectors $u_\ell$
span $\mathbb F_2^n$. In this case, the true label
$\alpha$ is the unique solution of the linear system
and is therefore returned by the algorithm.
Consequently, the total variation distance is zero
with probability at least $1-\delta/2\geq 1-\delta$,
which establishes Condition~1.
Also notice, that Condition~2 follows because, on $E$, the returned
label is consistent with at least one sample.
For Condition~3, if $T$ is consistent with $\alpha$,
then on $E$, $\alpha$ is a solution of the system
and is therefore returned with nonzero probability.

\emph{Classical hardness.}
Consider the supervised concept class
\[
\mathcal F=\{f^\alpha\}_{\alpha\in S_n},
\qquad
f^\alpha(x,u):=f_n(x)\oplus(\alpha\cdot u),
\]
with input distribution $\mathcal U:=U_{\mathcal L_P}\times U_n^\times$, where $U_n^\times$ is uniform over the nonzero $n$-bit strings.
Each generative dataset is equivalently a supervised dataset with inputs $v=(x,u)$ and labels
$y=f^\alpha(v)$. Moreover,
\[
\|\mathcal D_n^\alpha-\mathcal D_n^\beta\|_{\TV}
=\mathbb E_{v\sim\mathcal U}
|f^\alpha(v)-f^\beta(v)|.
\]
Since $u\neq 0^n$, both labels are admissible for every input in the support of $\mathcal U$.
The notions of dataset consistency and inconsistency therefore coincide in the two settings.
Consequently, an efficient classical identification algorithm satisfying Definition~10 would satisfy Definition~8 of~\cite{molteni2025quantum} for $\mathcal F$ under $\mathcal U$.

For any $\alpha\neq\beta$, we have
\[
\mathbb E_{v\sim\mathcal U}
|f^\alpha(v)-f^\beta(v)|
=\frac{2^{n-1}}{2^n-1}\geq\frac12,
\]
so $\mathcal F$ is $\tfrac12$-distinct.
Furthermore, $f^0(x,u)=f_n(x)$ is the characteristic function of a padded $\PromiseBQP$ problem
$\mathcal L'_P$.

Theorem~10 of~\cite{molteni2025quantum} therefore yields $(\mathcal L'_P,\mathcal U)\in
{\HeurBPPsNP}^{\NP^{\NP}}$.
Since $f^0$ is independent of $u$, the same inclusion holds for $(\mathcal L_P,U_{\mathcal L_P})$ by padding the input with $u\sim U_n^\times$.
\end{proof}

\section{Proofs for moment-matching spoofing}
\label{app:mm-hardness}

\subsection{Spoofing under an entropy promise}
\begin{lemma}[Reconstruction under an entropy promise]\label{lemma:reconstruction  under an entropy promise from values}
Let $\mathcal U$ denote the uniform distribution.
There exists a randomized classical algorithm with the following guarantee.
Given $\varepsilon\in(0,1)$, $\Delta\geq0$, and a list $\bigl(\{S_j\}_{j=1}^m,\{a_j\}_{j=1}^m\bigr)$, where $S_j\subseteq[n]$, $a_j\in[-1,1]$, and $m=\poly(n)$, suppose some distribution $D^\star$ satisfies
\begin{equation}
    \max_{j\in[m]}
    \left|\mu_{D^\star}(S_j)-a_j\right|
    \leq \frac{\varepsilon}{4},
    \qquad
    D_{\mathrm{KL}}(D^\star\|\mathcal U)\leq\Delta.
\end{equation}
Then, with probability at least $2/3$, the algorithm outputs a classical sampler for a distribution $D'$ satisfying $\max_{j\in[m]} \left|\mu_{D'}(S_j)-a_j\right|\leq\varepsilon$.
The construction time and the time per generated sample are both bounded by $\poly(n,\Delta,\frac1\varepsilon)\cdot \exp \bigl(\mathcal{O}(\Delta/\varepsilon)\bigr)$.
In particular, both are polynomial in $n$ when $\Delta=O(\log n)$ and $\varepsilon$ is fixed.
\end{lemma}

\begin{proof}

\emph{Algorihtm.}
Initialize $Q_0=\mathcal U$.
At each iteration $t$, for every $1 \leq j\leq m$ draw $N$ independent samples from $Q_t$ and compute empirical estimates
$\widetilde\mu_t(S_j)$.
If $\max_{j\in[m]}|a_j-\widetilde\mu_t(S_j)| \leq\frac{3\varepsilon}{4}$ stop and retain $Q_t$.
Otherwise, choose any $j$ violating this inequality, set $s_t=\operatorname{sign}\bigl(a_j-\widetilde\mu_t(S_j)\bigr)$ and update
\begin{equation}
    Q_{t+1}(x) =
    \frac{
        Q_t(x)\exp\bigl(\eta s_t\chi_{S_j}(x)\bigr)
    }{
        \mathbb E_{y\sim Q_t}
        \exp\bigl(\eta s_t\chi_{S_j}(y)\bigr)}
\end{equation}
with $\eta=\frac{3\varepsilon}{8}$. 
Allow at most $K$ (we specify below) iterations, returning failure if no stopping condition is met.

\medskip
\noindent\emph{Accuracy of the estimates and stopping rule.}
Since each parity takes values in $[-1,1]$, Hoeffding's
inequality gives
\[
    \Pr\!\left[
        |\widetilde\mu_t(S_j)-\mu_{Q_t}(S_j)|
        >\frac{\varepsilon}{8}
    \right]
    \leq
    2\exp\!\left(-\frac{N\varepsilon^2}{128}\right).
\]
There are at most $K$ estimation rounds, each involving
$m$ moments. Choose $N=\left\lceil \frac{128}{\varepsilon^2}\log(12mK)\right\rceil$.
A union bound therefore gives
\[
    \Pr\!\left[
        \text{at least one estimate has error greater
        than }\varepsilon/8
    \right]
    \leq mK\cdot\frac{1}{6mK}
    =\frac16.
\]
Conditioned on the event $\left\{|\widetilde\mu_t(S_j)-\mu_{Q_t}(S_j)|\leq\frac{\varepsilon}{8} \text{ for all executed rounds and all }j \right\}$, whenever the stopping condition holds, $|\mu_{Q_t}(S_j)-a_j|\leq|\mu_{Q_t}(S_j)-\widetilde\mu_t(S_j)|+|\widetilde\mu_t(S_j)-a_j|\leq\frac{7\varepsilon}{8}$ for every $j\in[m]$.

\medskip
\noindent\emph{Progress and termination.}
Denote $\Phi_t=D_{\mathrm{KL}}(D^\star\|Q_t)$.
Initially $\Phi_0\leq\Delta$, and $\Phi_t\geq0$ for
every $t$. If an update is performed using moment $j$,
then the promise and the estimation bound imply
\[
\begin{aligned}
    s_t\bigl(
        \mu_{D^\star}(S_j)-\mu_{Q_t}(S_j)
    \bigr)
    &\geq
    |a_j-\widetilde\mu_t(S_j)|
    -|\mu_{D^\star}(S_j)-a_j|
    -|\widetilde\mu_t(S_j)-\mu_{Q_t}(S_j)|\\
    &>
    \frac{3\varepsilon}{4}
    -\frac{\varepsilon}{4}
    -\frac{\varepsilon}{8}
    =\eta.
\end{aligned}
\]
Using the update formula, we obtain
\[
\begin{aligned}
    \Phi_t-\Phi_{t+1}
    &=
    \eta s_t\mu_{D^\star}(S_j)
    -\log\mathbb E_{Q_t}
        e^{\eta s_t\chi_{S_j}}\\
    &\geq
    \eta s_t
    \bigl(\mu_{D^\star}(S_j)-\mu_{Q_t}(S_j)\bigr)
    -\frac{\eta^2}{2}\\
    &\geq\frac{\eta^2}{2}.
\end{aligned}
\]
The first inequality is Hoeffding's lemma, applied to
$s_t\chi_{S_j}\in[-1,1]$.
Consequently, after $t$ updates, $0\leq\Phi_t\leq\Delta-\frac{t\eta^2}{2}$.
Thus at most $K = \lfloor2\Delta/\eta^2\rfloor$ updates
can occur.



\medskip
\noindent\emph{Sampling during construction.}
After $t$ updates,
\begin{equation}
    Q_t(x)\propto\mathcal U(x)e^{F_t(x)},
    \qquad
    F_t(x)=\eta\sum_{r=0}^{t-1}s_r\chi_{S_{j_r}}(x).
\end{equation}
The stored updates allow us to evaluate $F_t(x)$.
To generate a sample, repeatedly draw $x\sim\mathcal U$
and accept it with probability $e^{F_t(x)-\eta t}$.
The accepted string follows $Q_t$, since its probability
is proportional to $\mathcal U(x)e^{F_t(x)}$.
Moreover, $|F_t(x)|\leq\eta t$, so each attempt succeeds
with probability at least $e^{-2\eta t}$.

To ensure bounded construction time, allow at most
\[
    B_{\mathrm{train}}
    =\left\lceil e^{2\eta K}\log(6KN)\right\rceil
\]
attempts per requested sample, returning failure if none
is accepted. Since $t\leq K$, the probability of this
failure for any one call is at most
\[
    (1-e^{-2\eta K})^{B_{\mathrm{train}}}
    \leq e^{-B_{\mathrm{train}}e^{-2\eta K}}
    \leq\frac{1}{6KN}.
\]
There are at most $KN$ sampling calls, so the probability
that any call fails is at most $1/6$.
Until such a failure, the procedure is identical to
the version without attempt limits using the same
random draws. Combining this bound with the probability
of inaccurate moment estimates, also at most $1/6$,
the construction succeeds with probability at least
$1-1/6-1/6=2/3$.

\medskip
\noindent\emph{The output sampler.}
After construction terminates, the stored updates specify
a distribution $Q_T$ satisfying
$\max_j|\mu_{Q_T}(S_j)-a_j|\leq7\varepsilon/8$.
To generate each new sample run rejection
sampling for at most $B_{\mathrm{out}} =\left\lceil e^{2\eta T}\log(32/\varepsilon)\right\rceil$
attempts. Output the first accepted string, or $0^n$ if
all attempts fail.
Since each attempt succeeds with probability at least
$e^{-2\eta T}$, the probability of returning $0^n$ is at most $\varepsilon/32$.
Conditional on acceptance, the output follows $Q_T$.
Thus the fallback changes each parity moment by at most
$2\rho\leq\varepsilon/16$, and the actual output
distribution $D'$ satisfies
\[
    \max_{j\in[m]}|\mu_{D'}(S_j)-a_j|
    \leq\frac{7\varepsilon}{8}
       +\frac{\varepsilon}{16}
    <\varepsilon.
\]
\medskip
\noindent\emph{Runtime.}
The construction uses at most
$K=O(1+\Delta/\varepsilon^2)$ estimation rounds,
each requiring $N$ samples. Each rejection-sampling
attempt requires only polynomial time in $n$ and $K$:
we draw a uniform string and evaluate the stored
parity updates.

The exponential cost comes from the number of attempts
allowed per sample, which is bounded by
$e^{2\eta K}$ times logarithmic factors. Since
$\eta=3\varepsilon/8$ and
$K=\lfloor2\Delta/\eta^2\rfloor+1$,
\[
    2\eta K
    \leq\frac{4\Delta}{\eta}+2\eta
    =\frac{32\Delta}{3\varepsilon}
      +\frac{3\varepsilon}{4}.
\]
Consequently, both the total construction time and
the time per output sample are bounded by
\[
    \operatorname{poly}(n,m,1+\Delta,\varepsilon^{-1})
    \exp\!\bigl(O(\Delta/\varepsilon)\bigr).
\]
The acceptance probabilities can be approximated
with sufficient precision to keep the additional
moment error below the remaining $\varepsilon/16$
margin, with only polynomial overhead.
Since $m=\operatorname{poly}(n)$, the claimed runtime
bound follows. In particular, for
$\Delta=O(\log n)$ and fixed $\varepsilon$, the
exponential factor is $e^{O(\log n)}=n^{O(1)}$,
so both runtimes are polynomial in $n$.
\end{proof}

\begin{theorem}[Circuit spoofing in collision free regime]
\label{thm:circuit-moment-spoofing}
Fix constants $\kappa\geq0$ and $\varepsilon\in(0,1)$.
Suppose the output distribution $D_{C_n}$ satisfies $\sum_{x\in\mathcal X_n}D_{C_n}(x)^2 \leq \frac{n^\kappa}{|\mathcal X_n|}$, where $\mathcal X_n$ is sample space.
Given the description of IQP circuit (or optical network for Boson Sampling problem)  $C_n$ and any supplied list $\mathcal S^n=(S_1,\ldots,S_m)$ with $m=\operatorname{poly}(n)$, a randomized classical algorithm outputs, with probability at least $2/3$, a classical sampler for a distribution $D'_n$ on $\mathcal X_n$ satisfying $\Delta_{\mathcal S^n}^{\mathrm{max}}(D_{C_n},D'_n)\leq\varepsilon$.
In particular, the runtime is $\poly(n,\frac{1}{\varepsilon})\cdot n^{O(\kappa/\varepsilon)}$, which is $\poly(n)$ for fixed $\kappa$ and $\varepsilon$.
\end{theorem}
\begin{proof}
Let $\mathcal U_{\mathcal X_n}$ denote the uniform distribution on $\mathcal X_n$.
By Jensen's inequality and the collision promise,
\begin{equation}
\begin{aligned}
    D_{\mathrm{KL}}
    (D_{C_n}\|\mathcal U_{\mathcal X_n})
    &=
    \mathbb E_{x\sim D_{C_n}}
    \log\bigl(|\mathcal X_n|D_{C_n}(x)\bigr)\\
    &\leq
    \log\left(
        |\mathcal X_n|
        \sum_{x\in\mathcal X_n}D_{C_n}(x)^2
    \right)
    \leq\kappa\log n.
\end{aligned}
\end{equation}
For the circuit families we consider each parity moments admit classical
additive estimation in polynomial time.
Estimate all $m$ moments to obtain values
$\{S_j\}_{j=1}^{m}$ such that, with probability
at least $5/6$,
\begin{equation}
    \max_{j\in[m]}
    |a_j-\mu_{D_{C_n}}(S_j)|
    \leq\frac{\varepsilon}{8}.
\end{equation}
This simultaneous guarantee is obtained by assigning
failure probability at most $1/(6m)$ to each estimate
and applying a union bound.

Apply \cref{lemma:reconstruction  under an entropy promise from values}
with $D^\star=D_{C_n}$, $\Delta=\kappa\log n$, and reconstruction precision $\frac{\varepsilon}{2}$, its approximate-realizability promise holds.
Use the reconstruction procedure with failure
probability at most $1/6$, obtained by increasing
the sample sizes and rejection-attempt limits
in its proof of~\cref{lemma:reconstruction  under an entropy promise from values} by constant factors.
It then outputs a sampler for $D'_n$ satisfying
\[
    \max_{j\in[m]}
    |\mu_{D'_n}(S_j)-a_j|
    \leq\frac{\varepsilon}{2}.
\]
Consequently,
\[
\begin{aligned}
    \Delta_{\mathcal S^n}^{\max}(D_{C_n},D'_n)
    &\leq
    \max_j|\mu_{D_{C_n}}(S_j)-a_j|
    +\max_j|a_j-\mu_{D'_n}(S_j)|\\
    &\leq
    \frac{\varepsilon}{8}
    +\frac{\varepsilon}{2}
    <\varepsilon.
\end{aligned}
\]
The probability that either moment estimation or
reconstruction fails is at most $1/6+1/6=1/3$,
giving the required success probability.
Finally, substituting the chosen parameters into the reconstruction runtime gives
\begin{equation}
    \poly\left(n,\frac1\varepsilon\right)\cdot \exp\left(\mathcal{O}\left(\frac{\kappa\log n}{\varepsilon}\right)\right) = \poly\left(n,\frac1\varepsilon\right)\cdot n^{O(\kappa/\varepsilon)}
\end{equation}
The initial moment-estimation step has polynomial
cost, and the same bound applies to the time of samples generation.
\end{proof}

\subsection{Hardness of values-input moment-matching problem}
We establish two complementary hardness results for the values-input moment-matching problem.
The first concerns average moment matching, under the promise that the supplied numerical targets are approximately realizable by some distribution.
The second strengthens the promise to exact realizability but requires the reconstructed sampler to approximate every listed moment individually. 
Both problems are computationally hard even at constant accuracy and when the supplied parities involve at most three bits.

\paragraph{Average moment matching.}
The reduction is from H{\aa}stad's optimal inapproximability result for systems of linear equations over $\mathbb{F}_2$ with exactly three variables per equation (Max-E3-LIN2).

\begin{theorem}[Max-E3-LIN2, \cite{haastad2001some}]\label{thm:hastad}
For every constant $\delta\in(0,1/4)$ the following promise problem is
$\NP$-hard. Given a system of $m$ equations
$x_{i_t}\oplus x_{j_t}\oplus x_{k_t}=b_t$, $t\in[m]$, with $b_t\in\{0,1\}$,
distinguish:
\begin{itemize}
\item \textup{YES}: some assignment satisfies at least $(1-\delta)m$ equations;
\item \textup{NO}: every assignment satisfies at most $(\tfrac12+\delta)m$
equations.
\end{itemize}
\end{theorem}
 
\begin{lemma}[Average error equals unsatisfied mass]\label{lem:err-sat}
Let $(S_t,a_t)_{t\in[m]}$ arise from an \textup{E3-LIN2} system via
$S_t=\{i_t,j_t,k_t\}$ and $a_t=(-1)^{b_t}$. For every distribution $D$ on
$\{0,1\}^n$,
\[
\frac1m\sum_{t=1}^{m}\bigl|\mu_D(S_t)-a_t\bigr|
=2\Bigl(1-\E_{x\sim D}\bigl[\operatorname{sat}(x)\bigr]\Bigr),
\]
where $\operatorname{sat}(x):=\tfrac1m\,\#\{t:\;x\text{ satisfies equation } t\}$.
\end{lemma}
\begin{proof}
Since $a_t\in\{\pm1\}$ and $\mu_D(S_t)\in[-1,1]$, we have
$|\mu_D(S_t)-a_t|=1-a_t\,\mu_D(S_t)$. The quantity
$a_t\chi_{S_t}(x)=(-1)^{\,b_t+x_{i_t}+x_{j_t}+x_{k_t}}$ equals $+1$ iff $x$
satisfies equation $t$, so with
$p_t:=\Pr_{x\sim D}[x\text{ satisfies equation }t]$ we get
$a_t\,\mu_D(S_t)=2p_t-1$ and $|\mu_D(S_t)-a_t|=2(1-p_t)$. Averaging over $t$
and exchanging the order of the expectations yields the claim.
\end{proof}

\begin{theorem}[Average moment matching from approximately realizable targets]
Fix any constant $\varepsilon_0 \in (0,4/9)$. Unless $\NP\subseteq\BPP$, no randomized polynomial-time classical algorithm has the following guarantee: given a list $(S_j,a_j)_{j=1}^m$, with $|S_j|=3$, $a_j\in\{-1,1\}$ and $m=\mathrm{poly}(n)$, under the promise that there exists a distribution $D^\star$ on $\{0,1\}^n$ satisfying $\frac{1}{m}\sum_{j=1}^m |\mu_{D^\star}(S_j)-a_j|\leq \frac{\varepsilon_0}{4}$, the algorithm outputs, with probability at least $2/3$, a polynomial-time classical sampler for a distribution $D'$ satisfying
$\frac{1}{m}\sum_{j=1}^m |\mu_{D'}(S_j)-a_j|\leq \varepsilon_0$.
The analogous statement holds for quantum construction and sampling algorithms unless $\NP\subseteq\BQP$.
\end{theorem}

\begin{proof}
Reduce from the Max-E3-LIN2 promise problem with $\delta:=\varepsilon_0/8$. Given an instance of Max-E3-LIN2, set $S_t=\{i_t,j_t,k_t\}$ and $a_t=(-1)^{b_t}$.

In the YES case, a point mass at a $(1-\delta)$-satisfying assignment has average moment error at most $2\delta=\varepsilon_0/4$, by the preceding lemma. Hence the approximate-realizability promise holds.

In the NO case, every assignment satisfies at most a $1/2+\delta$ fraction of the equations. Therefore, for every distribution $D$ on $\{0,1\}^n$, the preceding lemma gives
\[
    \frac{1}{m}\sum_{t=1}^m
    |\mu_D(S_t)-a_t|
    \geq 1-2\delta
    =1-\frac{\varepsilon_0}{4}
    >2\varepsilon_0,
\]
where the last inequality follows from $\varepsilon_0<4/9$.

Suppose an algorithm with the stated reconstruction guarantee exists. Run it with a polynomial-time cutoff and reject if it fails to return a valid sampler. Otherwise, draw independent samples from the returned sampler, also imposing a polynomial-time cutoff on sampling. Using the identity in the preceding lemma and Hoeffding's inequality, $O(\varepsilon_0^{-2})$ samples suffice to estimate the average moment error to additive accuracy $\varepsilon_0/4$ with probability at least $5/6$.

Accept if the estimated error is at most $3\varepsilon_0/2$. In the YES case, the reconstruction succeeds with probability at least $2/3$, and conditional on successful reconstruction, the verification accepts with probability at least $5/6$. In the NO case, no distribution achieves average error below $2\varepsilon_0$, so the verification rejects with probability at least $5/6$.

Thus, after constant repetition and amplification, we obtain a bounded-error polynomial-time algorithm for Max-E3-LIN2, implying $\NP\subseteq\BPP$. The quantum case follows by the same argument, with classical post-processing of the measured samples, implying $\NP\subseteq\BQP$.
\end{proof}

\paragraph{Maximum moment matching.}
We now strengthen the input promise to exact realizability.
We show that even when the supplied values are the exact moments of some distribution, constructing a sampler that approximates every listed moment individually remains computationally hard at constant accuracy.
The reduction is from the hardness of approximating the maximum 3-colorable subgraph problem~\cite{guruswami2013}.
\begin{theorem}[Maximum moment matching from exactly realizable targets]
There exists a constant $\varepsilon_0>0$ such that, unless
$\NP \subseteq \BPP$, no randomized polynomial-time
classical algorithm has the following guarantee: given $\bigl(\{S_j\}_{j=1}^{m},\{a_j\}_{j=1}^{m}\bigr)$, where $S_j\subseteq[n]$, $|S_j|\leq 3$, $a_j\in\{-1,-1/3,1/3\}$, and $m=\operatorname{poly}(n)$, under the promise that some distribution $D^\star$ on $\{0,1\}^n$ satisfies $\mu_{D^\star}(S_j)=a_j$ for every $j\in[m]$, the algorithm outputs, with probability at least $2/3$, a polynomial-time classical sampler for a distribution $D'$ satisfying
\[
\max_{1\leq j\leq m}
\left|\mu_{D'}(S_j)-a_j\right|
\leq \varepsilon_0.
\]
\end{theorem}

\begin{proof}
We reduce from the NP-hard problem of distinguishing 3-colorable graphs from graphs for which every 3-coloring
leaves at least a constant fraction $\gamma>0$ of edges monochromatic~\cite{guruswami2013}.
For each vertex $v$, introduce three binary variables $x_{v,1},x_{v,2},x_{v,3}$ encoding its color.
We prescribe the following parity moments:
\begin{align*}
    \mu(\{(v,c)\}) &= 1/3,\\
    \mu(\{(v,1),(v,2),(v,3)\}) &= -1,\\
    \mu(\{(u,c),(v,c)\}) &= -1/3,
\end{align*}
where the last constraint is imposed for every edge $(u,v)$ and color $c$.

In the YES case, these moments are exactly realizable by the distribution obtained by uniformly permuting the three colors of a fixed proper coloring.

Conversely, if a distribution matches all the prescribed moments to additive error $\varepsilon_0$, the first two
constraints ensure that each vertex has exactly one active color with probability $1-O(\varepsilon_0)$, while the third ensures that adjacent vertices share an active color with probability $O(\varepsilon_0)$.
Decoding a sample into a coloring, assigning arbitrary colors to incorrectly encoded vertices, therefore yields
a coloring whose expected fraction of monochromatic edges is $O(\varepsilon_0)$.
Choosing $\varepsilon_0$ sufficiently small compared to $\gamma$, such a coloring violates fewer than a $\gamma$-fraction of edges with constant probability.

An efficient reconstruction algorithm would thus distinguish the YES and NO instances with bounded error,
implying $\NP\subseteq\BPP$. The quantum case follows analogously.
\end{proof}

\subsection{Discrete-logarithm model}\label{app:dlog}

\paragraph{A non-spoofable model with tractable moments beyond IQP}

Consider a family of cyclic groups $G=\langle g\rangle$ of prime order $p$
with efficient group operations. The public model description specifies
$G$, $p$, $g$, and a group element $h=g^s$. The secret $s$ is the unique
integer in $\{0,\ldots,p-1\}$ satisfying this equation. Recovering $s$
from the public description is the discrete-logarithm problem.
To define the generator, let $k=\lceil\log_2 p\rceil$ and fix a public
representation of the finite field $K=\mathbb F_{2^k}$ with binary basis
$e_0,\ldots,e_{k-1}$. We encode $s$ as a field element $\sigma$ by using
its binary digits as basis coordinates:
\[
s=\sum_{i=0}^{k-1}s_i2^i
\qquad\longmapsto\qquad
\sigma=\sum_{i=0}^{k-1}s_i e_i\in K.
\]
Knowing $\sigma$ therefore suffices to recover $s$ by reading off its
coordinates. The role of $\sigma$ in the model is to specify the map
$u\mapsto\sigma u$, where the product is multiplication in $K$.
For fixed $\sigma$, this is a binary linear map on the $k$ bits
representing $u$. A quantum generator uses Shor's algorithm to recover
$s$ from $h$, draws $U$ uniformly from $K$, and outputs the two $k$-bit
strings representing $(U,V)=(U,\sigma U)$. Write $D_h$ for this law.
\emph{Each requested parity moment is easy to compute classically.}
Let $\mathrm{Tr}(x)=\sum_{i=0}^{k-1}x^{2^i}\in\mathbb F_2$ denote the
field trace. Every parity of the $2k$ output bits can be written as
\[
\chi_{a,b}(u,v)=(-1)^{\mathrm{Tr}(au+bv)},\qquad a,b\in K.
\]
Indeed, the trace pairing is nondegenerate, so every binary linear
form on the coordinates of $u$ is $\mathrm{Tr}(au)$ for a unique $a$,
obtainable from the bit mask using the public dual basis. The same
holds for $v$. Substituting $V=\sigma U$ gives the target moment
\[
\mu_h(a,b)
=\mathbb E_{D_h}\chi_{a,b}(U,V)
=\mathbb E_{U}(-1)^{\mathrm{Tr}((a+b\sigma)U)}
=\mathbf 1[a=b\sigma].
\]
The last equality holds because a nonzero binary linear form is balanced
on uniform $U$, whereas the zero form always gives sign $+1$.
If $b=0$, one need only check whether $a=0$. If $b\ne0$, compute
$a/b=ab^{-1}$ in $K$ and read its basis coordinates as a binary integer
$j$. The moment is one exactly when $j<p$ and $g^j=h$. Thus the public
description gives an efficient classical algorithm for evaluating any
specified moment exactly.
\emph{An efficient sampler matching all parity moments would recover the
discrete logarithm.}
Suppose we had a classical sampler that, given the public description,
produced a pair $(U,V)$ from a single distribution $Q_h$ satisfying
\[
\left|\mathbb E_{Q_h}\chi_{a,b}(U,V)-\mu_h(a,b)\right|
\le\varepsilon
\qquad\text{for every }a,b\in K.
\]
To see what this simultaneous guarantee implies, fix any output $(u,v)$.
Then
\[
\mathbf 1[v=\sigma u]
=2^{-k}\sum_{b\in K}(-1)^{\mathrm{Tr}(b(v+\sigma u))}
=2^{-k}\sum_{b\in K}\chi_{b\sigma,b}(u,v).
\]
When $v=\sigma u$, every term equals one. Otherwise the signs cancel,
since $b\mapsto\mathrm{Tr}(b(v+\sigma u))$ is a nonzero binary linear
form. Every parity on the right has mean one under $D_h$, so each has
mean at least $1-\varepsilon$ under $Q_h$. Taking the expectation of
the identity therefore gives
\[
\Pr_{Q_h}[V=\sigma U]\ge 1-\varepsilon.
\]
The pair $(0,0)$ also satisfies this relation but reveals nothing about
$\sigma$. To control this case, apply the same identity to $u$ alone:
\[
\mathbf 1[u=0]=2^{-k}\sum_{a\in K}\chi_{a,0}(u,v).
\]
The $a=0$ term is identically one. Each of the remaining terms has
target mean zero, so its mean under $Q_h$ is at most $\varepsilon$.
Consequently $\Pr_{Q_h}[U=0]\le 2^{-k}+\varepsilon$, and hence
\[
\Pr_{Q_h}[U\ne0\ \text{and}\ V=\sigma U]
\ge 1-2\varepsilon-2^{-k}.
\]
The discrete-log algorithm now draws $(u,v)$ from the sampler.
If $u\ne0$, it computes $v/u:=v\,u^{-1}$, where $u^{-1}$ is the
multiplicative inverse of $u$ in $K$. On the event just bounded,
$v/u=(\sigma u)u^{-1}=\sigma$. The algorithm decodes $v/u$ as an
integer $j$ and checks that $j<p$ and $g^j=h$. For any fixed
$\varepsilon<1/2$, the probability of recovering the correct logarithm
in one draw is bounded below by a positive constant for all sufficiently
large $k$. Independent repetitions thus recover $s$ in expected
polynomial time if the sampler is efficient.
The reduction never evaluates the exponentially large sums above or
needs to know which parities have $a=b\sigma$. Those sums establish
the success probability of the division step. Under classical
discrete-log hardness, the separation is therefore between evaluating
any requested parity moment and sampling from one law that matches all
of them to constant error. It applies to deployment from the public
description alone: a genuine model sample with $U\ne0$ already reveals
$\sigma$ by the same division.

We note that this family is immediately spoofed if even a single sample point from the distribution is given. Nonetheless, it is informative in showing there is no fundamental reason why tractable parity-moments would prohibit a quantum advantage. We also note that it is possible to combine this model with IQP-type models to achieve expressivity, hardness at certain points, and tractable parity moments.

\subsection{A generalized IQP model that encode Simon's problem }\label{app: simon}
In this Appendix, we give the construction of the generalization of the IQP model which allows for a hardness
reduction from the so-called white-box Simon's problem, whose classical
intractability remains a standing assumption~\cite{ilango2025cryptography}.

In this problem, we are given a polynomial-size circuit description of a
function $f:\{0,1\}^n\rightarrow\{0,1\}^n$ satisfying Simon's promise:
there exists an unknown nonzero $s\in\{0,1\}^n$ such that
\begin{equation}
    f(x)=f(x') \quad\Longleftrightarrow\quad
    x\oplus x'\in\{0^n,s\}.
\end{equation}
The task is to recover $s$.

In our generalized IQP model, the diagonal operator is given by
\begin{equation}
    D_g|x\rangle =
    \exp\left(-i\frac{2\pi}{2^n}g(x)\right)|x\rangle,
\end{equation}
where $g:\{0,1\}^n\rightarrow\{0,1\}^n$ is an arbitrary
efficiently computable classical function, whose outputs are interpreted
as integers. Such an operator can be efficiently implemented using
reversible computation, phase kickback and uncomputation.
This model contains standard IQP as a special case, up to the
discretization of rotation angles.

First, parity moments remain efficiently estimable classically.
This follows directly from the simulation techniques of
Van den Nest~\cite{nest2009simulating}.
Writing $\theta_g(x)=2\pi g(x)/2^n$ and using
$H^{\otimes n}Z(a)H^{\otimes n}=X(a)$, we obtain
\begin{align*}
    \mu_g(a)
    &= \langle +^{\otimes n}|D_g^\dagger X(a)D_g
       |+^{\otimes n}\rangle\\
    &= \frac{1}{2^n}\sum_{x,x'}
       e^{i(\theta_g(x')-\theta_g(x))}
       \langle x'|X(a)|x\rangle\\
    &= \mathbb{E}_{x}\left[
       \cos\big(\theta_g(x\oplus a)-\theta_g(x)\big)
       \right],
\end{align*}
where the last equality exploits the permutation
$X(a)|x\rangle=|x\oplus a\rangle$.
Since the integrand is bounded and efficiently computable,
Monte Carlo estimation achieves additive error $\epsilon$ using
$O(1/\epsilon^2)$ evaluations for constant confidence.

For the reduction, given a Simon function $f$, consider generalized
IQP on $2n$ qubits with
\begin{equation}
    g(x,z)=2^{2n-1}(z\cdot f(x)),
\end{equation}
where the inner product is over $\mathbb{F}_2$.
This function induces exclusively phases $0$ and $\pi$, giving
\begin{equation}
    D_g|x,z\rangle=(-1)^{z\cdot f(x)}|x,z\rangle.
\end{equation}
Let $(y,w)$ denote the output of this circuit. The parity moments
acting only on the first $n$ output bits are
\begin{align}
    \mu_g(a,0^n)
    &=\mathbb{E}_{y,w}[(-1)^{a\cdot y}]\\
    &=\mathbb{E}_{x,z}
       [(-1)^{z\cdot(f(x\oplus a)\oplus f(x))}]\\
    &=\Pr_x[f(x\oplus a)=f(x)]\\
    &=
    \begin{cases}
        1, & a\in\{0^n,s\},\\
        0, & \text{otherwise}.
    \end{cases}
\end{align}
Here we used the orthogonality of binary characters and Simon's
promise.

Consider first a classical sampler matching these moments exactly.
Its marginal distribution on the first $n$ bits must be uniform
over $s^\perp=\{y:y\cdot s=0\pmod 2\}$, as all parity moments except the $s$-related are zero.
Thus, exactly as in Simon's quantum algorithm, collecting $O(n)$
samples and performing Gaussian elimination recovers $s$ with
high probability.
In the approximate case, let $\tilde q$ denote the marginal
distribution of the classical spoofer on the first $n$ bits.
Assuming that all parity moments are reproduced to additive
error $\epsilon$, we have
\begin{equation}
    \widehat{\tilde q}(s)\geq 1-\epsilon,\qquad
    |\widehat{\tilde q}(a)|\leq\epsilon
    \quad\forall a\notin\{0^n,s\}.
\end{equation}
Using the identity
$\widehat{\tilde q}(a)=2\Pr_{y\sim\tilde q}[a\cdot y=0]-1$,
these conditions respectively imply
\begin{equation}
    \Pr_{y\sim\tilde q}[s\cdot y=0]\geq 1-\frac{\epsilon}{2}
\end{equation}
and
\begin{equation}
    \Pr_{y\sim\tilde q}[a\cdot y=0]
    \leq\frac{1+\epsilon}{2}
    \quad\forall a\notin\{0^n,s\}.
\end{equation}
The former bounds the probability of sampling an incorrect
vector, while the latter guarantees sufficient coverage:
since every proper subspace $V\subsetneq s^\perp$ admits
an additional orthogonal vector $a\notin\{0^n,s\}$, we have
\begin{equation}
    \Pr_{y\sim\tilde q}[y\in V]
    \leq\Pr_{y\sim\tilde q}[a\cdot y=0]
    \leq\frac{1+\epsilon}{2}.
\end{equation}
Thus, as long as the correctly sampled vectors do not yet
span $s^\perp$, the probability of sampling a further correct,
linearly independent vector is at least $1/2-\epsilon$.
In particular, taking $4n$ independent samples, the probability of obtaining
any vector not orthogonal to $s$ is at most $2n\epsilon$.
Moreover, failure to span $s^\perp$ despite all samples being
orthogonal to $s$ would imply the existence of an additional
$a\notin\{0^n,s\}$ orthogonal to all sampled vectors.
By independence and the above bound, this occurs with probability
at most $((1+\epsilon)/2)^{4n}$ for any fixed such $a$.
A union bound therefore gives an overall failure probability
of at most
\begin{equation}
    2n\epsilon+
    (2^n-2)\left(\frac{1+\epsilon}{2}\right)^{4n}.
\end{equation}
For $\epsilon\leq 1/(100n)$, this is bounded by
\begin{equation}
    0.02+2^{-3n}e^{0.04},
\end{equation}
which is below $0.04$ for $n\geq2$.
Thus, conditional on successful construction of the spoofer,
Gaussian elimination recovers $s$ with probability at least $0.96$ over the randomness of the sampler.

This suffices for the reduction for a randomized solution for white-box Simon's problem.

We make a few remarks. The particular generalized IQP instances
used in this reduction involve only two phases, whereas standard
IQP allows arbitrary rotation angles. Conversely, standard IQP
restricts the phase function to admit a sparse Fourier
representation (modulo $2\pi$).
Thus, white-box Simon hardness does not directly imply
all-moment spoofing hardness for standard IQP, nor would efficient
spoofing of standard IQP imply efficient spoofing of the
generalized model. Furthermore, constant-error moment matching
does not immediately yield the same hardness conclusion, as
recovering $s$ from the approximate samples then encompasses
the learning parity with noise problem, for which no efficient
classical algorithm is known in general.

Finally, an efficient classical solution to white-box Simon's
problem would not in itself imply efficient worst-case
all-moment spoofing, even for standard IQP.

\section{Worst-case IQP moment spoofing without a training dataset}\label{app:dilute}

\begin{theorem}[Removing the dataset in IQP spoofing]
\label{thm:iqp-dilution}
 Suppose a randomized classical algorithm,
given the description of any $n$-qubit IQP circuit $C$ with arbitrary
parity-phase gates, any requested inverse-polynomial tolerance
$\epsilon$, and $N$ independent samples from its output distribution $D_C$, can efficiently
construct a classical sampler with output distribution $Q$ satisfying

\begin{equation}\label{eq: request_tolarance}
    \Delta_n^{\mathrm{all}}(D_C,Q)\leq\epsilon
\end{equation}

with probability at least $p$, for some fixed $p>1/2$. The probability
is over the dataset and the algorithm's randomness. Assume $N$ is
polynomially bounded in $n$ in the number of output qubits and independent
of the requested tolerance. 

Then, for any fixed $0<\rho<p-1/2$, there is an efficient randomized
classical algorithm that, given only the description of $C$ and
the tolerance $\epsilon$, constructs a classical sampler with the
same moment guarantee with probability at least $p-\rho$.
\end{theorem}

\begin{proof}
Fix an $n$-qubit IQP circuit $C$, a requested tolerance $\epsilon$,
and a constant $0<\rho<p-1/2$. We construct a larger IQP circuit $C'$
with output registers $(Y,Z,B)$, where $Y$ corresponds to the original
output, $Z$ is a $k$-qubit selector register, and $B$ is a flag.
Between its two Hadamard layers, $C'$ applies the diagonal gates of
$C$ and a Pauli-$Z$ gate on the flag, both controlled on the selector
being all zeros. For each parity-phase gate $e^{i\theta_j Z_{S_j}}$
in the diagonal layer of $C$, the diagonal layer of $C'$ applies
its selector-controlled version $e^{i\theta_j Z_{S_j}\otimes P_0}$,
where $P_0$ projects onto the all-zero selector state. Writing $P_0$
as a weighted sum of $2^k$ Pauli-$Z$ strings lets us express the
controlled gate as a product of commuting parity-phase gates.
The controlled flag gate decomposes in the same way. This gives
$O(2^k)$ parity-phase gates per controlled gate, so $C'$ is a
polynomial-size IQP circuit for $k=O(\log n)$.

 When $B=1$, the
register $Y$ follows the output distribution $D_C$. When $B=0$,
we choose $Y$ to be deterministically zero. Only one of the $2^k$ equally weighted selector states sets the
flag $B=1$ and produces an output of $C$ in the register $Y$, so $\lambda=2^{-k}$. Each
remaining state contributes amplitude $2^{-k}$ to the full
all-zero outcome. These amplitudes add to $1-\lambda$, giving
probability $(1-\lambda)^2$. Let $N'=N(n+k+1)$ be the prescribed
sample budget for $C'$. Since $N'$ is polynomially bounded in the
number of output qubits $n$, we can choose $k=O(\log n)$ such that
$2N'\lambda\leq\rho$. By a union bound, a genuine dataset for $C'$
then consists entirely of zeros with probability at least $1-\rho$.
We then construct the spoofer for $C$ by considering the classical sampler for $C'$ with this all-zero
dataset and the tolerance $\eta$ chosen below. Replacing the randomly
drawn dataset by the all-zero dataset reduces the spoofer's success
probability by at most $\rho$, so it returns a sampler meeting the
requested tolerance in Eq. (\ref{eq: request_tolarance}) with probability at least $p-\rho$.

 To relate the moments of $C'$ to those of $C$, consider a parity
$\chi_S(Y)$ on the original output register and the same parity
extended to include the flag bit, $\chi_S(Y)(-1)^B$. Including the
flag leaves the parity sign unchanged when $B=0$ and reverses it
when $B=1$. Half the difference between the two moments therefore
isolates the contribution from flagged outputs.
\begin{equation}\label{eq: difference moments}
\begin{aligned}
\frac12\left(
    \mathbb{E}_{D_{C'}}[\chi_S(Y)]
    - \mathbb{E}_{D_{C'}}[\chi_S(Y)(-1)^B]
\right)
&= \mathbb{E}_{D_{C'}}[\chi_S(Y)\mathbf{1}\{B=1\}] \\
&= \lambda\,\mathbb{E}_{D_{C'}}[\chi_S(Y)\mid B=1].
\end{aligned}
\end{equation}
Under $D_{C'}$, the conditional distribution of $Y$ given $B=1$
is $D_C$. Thus the right-hand side of Eq.~\eqref{eq: difference moments} is
$\lambda\mu_{D_C}(S)$, where $\mu_{D_C}(S)$ is the parity moment
we want to recover.

Let $Q$ be the output distribution of the returned sampler, and
suppose it matches every parity moment of $D_{C'}$ within $\eta$.
Write $\widetilde{\lambda}=\Pr_{Q}(B=1)$. Since
$\Pr(B=1)=(1-\mathbb{E}[(-1)^B])/2$, matching the parity moment
of the flag bit alone gives
\begin{equation}
    |\widetilde{\lambda}-\lambda| \leq \frac{\eta}{2}.
\end{equation}
For $\eta<2\lambda$, this ensures $\widetilde{\lambda}>0$, so we
can define the sampler's conditional parity moment
$\widetilde{\mu}(S)=\mathbb{E}_{Q}[\chi_S(Y)\mid B=1]$.

Applying the identity in Eq.~\eqref{eq: difference moments} to $Q$ expresses
$\widetilde{\lambda}\widetilde{\mu}(S)$ as half the difference
of the same two parity moments under $Q$. Each moment differs
from its value under $D_{C'}$ by at most $\eta$, so
\begin{equation}
    \bigl|\widetilde{\lambda}\widetilde{\mu}(S)
          -\lambda\mu_{D_C}(S)\bigr|
    \leq \frac{\eta+\eta}{2} = \eta.
\end{equation}
To compare the conditional moments, we put both on the same
scale by replacing $\widetilde{\lambda}$ with $\lambda$ in the
sampler's term. Since a parity takes values in $\{-1,1\}$, we
have $|\widetilde{\mu}(S)|\leq 1$. The triangle inequality then
gives
\begin{equation}
\begin{aligned}
    \lambda\bigl|\widetilde{\mu}(S)-\mu_{D_C}(S)\bigr|
    &\leq
    \bigl|\widetilde{\lambda}\widetilde{\mu}(S)
          -\lambda\mu_{D_C}(S)\bigr|
    + |\lambda-\widetilde{\lambda}|\,|\widetilde{\mu}(S)| \\
    &\leq \eta+\frac{\eta}{2} \leq 2\eta.
\end{aligned}
\end{equation}
Dividing by $\lambda$ gives an error bound of $2\eta/\lambda$ for
each conditional parity moment. Choosing the inverse-polynomial
tolerance $\eta=\lambda\epsilon/4$ makes this bound $\epsilon/2$ and ensures
that the flag probability satisfies
$\widetilde{\lambda}\geq\lambda-\eta/2\geq\lambda/2$.
To sample from the conditional distribution of $Y$ given $B=1$,
we draw independently from the distribution output $Q$ of the sampler and return $Y$ from the
first draw with $B=1$. Each independent draw has $B=1$ with probability $\widetilde{\lambda}$,
so the expected number of draws up to and including the first flagged
output is $1/\widetilde{\lambda}\leq 2/\lambda$. To bound the number of draws in every run, we allow at most
$M=\lceil(2/\lambda)\log(4/\epsilon)\rceil$ draws and return $0^n$
if no flag appears. The probability of sampling $M$ samples without
a flag is
\begin{equation}
    (1-\widetilde{\lambda})^M
    \leq e^{-\widetilde{\lambda}M}
    \leq e^{-\lambda M/2}
    \leq \epsilon/4.
\end{equation}
On this event, returning $0^n$ in place of the first flagged output
can change a parity value by at most $2$, since parity values are
in $\{-1,1\}$. The cutoff therefore adds at most
$2(\epsilon/4)=\epsilon/2$ to the error of each parity moment. The
resulting sampler thus matches all parity moments of $D_C$ within
$\epsilon$ with probability at least $p-\rho$. Both construction and
sampling take polynomial time, and the reduction uses only the
description of $C$ and the tolerance $\epsilon$.
\end{proof}

\end{document}